\documentclass[
 aps,
 prapplied,
 reprint,
 superscriptaddress,
 amsmath,amssymb,
 longbibliography,
 nofootinbib,
 floatfix,
]{revtex4-2}

\usepackage{graphicx}
\usepackage{physics}
\usepackage{siunitx}
\usepackage{bbm}
\usepackage{bbold}   
\usepackage{array}
\usepackage{tikz}
\usepackage{bm}
\usepackage[colorlinks=true,allcolors=blue,breaklinks=true]{hyperref}
\usepackage{orcidlink}
\makeatletter
\let\selectlanguage\@gobble
\makeatother

\newcommand{\cmmnt}[1]{\ignorespaces}

\begin{document}

\title{
Toward efficient control of solid-state ensemble quantum memories using waveguide geometry}

\author{Micka\"el Chan}
\affiliation{Thales Research and Technology, 91767 Palaiseau, France}

\author{Alban Ferrier \orcidlink{0000-0002-4638-4754}}
\affiliation{Chimie ParisTech, PSL University, CNRS, Institut de Recherche de
Chimie, 75005 Paris, France}
\affiliation{Facult\'e des Sciences et Ing\'enierie, Sorbonne Universit\'e,
UFR933, 75005 Paris, France}

\author{Perrine Berger \orcidlink{0000-0002-3763-1004}}
\affiliation{Thales Research and Technology, 91767 Palaiseau, France}

\author{Sacha Welinski \orcidlink{0000-0003-3106-9679}}
\email{sacha.welinski@thalesgroup.com}
\affiliation{Thales Research and Technology, 91767 Palaiseau, France}

\date{\today}

\begin{abstract}
Multimode quantum memories are a key resource for quantum information networks. Rare-earth-ion-doped crystals are among the leading platforms for such function. However, the weak oscillator strength of their optical transitions limits the attainable Rabi frequency, which constrains the duration and the optical power of the control pulses, especially for large memory bandwidths. Since the dopant concentration is often kept low to prevent interaction-induced decoherence, centimetre-long crystals are typically required, over which free-space beams diverge: tight focusing raises the maximal Rabi frequency at the expense of its homogeneity along the crystal. In this article, we compare the waveguide and bulk geometries for the control of such memories, using Pr$^{3+}$, Eu$^{3+}$ and $^{171}$Yb$^{3+}$ in Y$_2$SiO$_5$ as examples. We show that waveguide confinement gives access to small mode radii beyond the practical reach of free-space optics, while keeping the Rabi frequency uniform along the sample, which improves the transfer efficiency of the control pulses. This makes it possible either to reduce the optical power required for temporal multiplexing or to increase the temporal multiplexing capacity of the memory. Qualitative advantages of the waveguide geometry are also discussed, paving the way toward efficient, massively multiplexed and scalable quantum memories.
\end{abstract}

\keywords{quantum memory, rare-earth-ion-doped crystals, atomic frequency comb,
spin-wave storage, adiabatic population transfer, integrated photonics,
temporal multiplexing}

\maketitle

\section{Introduction}
Quantum information networks aim to establish a link between quantum computers and sensors, enhanced through multiple entanglement sharing \cite{kimble_quantum_2008, komar_quantum_2014, zhang_distributed_2021, cirac_distributed_1999}. They rely on quantum repeaters to overcome the exponential loss of direct fibre transmissions \cite{sangouard_quantum_2011, briegel_quantum_1998, bussieres_prospective_2013, inagaki_entanglement_2013}. In repeater architectures based on the DLCZ (Duan, Lukin, Cirac, and Zoller) \cite{duan_long-distance_2001} and its variant schemes, the achievable entanglement creation and distribution rate can be significantly increased by the use of multimode quantum memories (QMs) \cite{sangouard_quantum_2011}. Memories able to store simultaneously multiple modes can greatly raise the entanglement generation rate \cite{simon_quantum_2007}, which is crucial, especially when relying on probabilistic photon sources. Multimode storage in the spectral \cite{sinclair_spectral_2014}, spatial \cite{ortu_multimode_2022} or temporal domain \cite{businger_optical_2020}, is therefore one of the central requirements for a QM \cite{ortu_multimode_2022}.

Rare-earth-ion-doped crystals (REIDCs) are among the most promising solid-state platforms for QMs, offering long coherence times and large ratios of inhomogeneous to homogeneous linewidths~\cite{sun_rare_2005, goldner_rare_2015, arimondo_chapter_2018}. Among the memory protocols implemented in these materials, the atomic frequency comb (AFC) protocol with its spin-wave (SW) extension is particularly attractive for its ability to support multidimensional multiplexing~\cite{afzelius_multimode_2009, nunn_multimode_2008}. A functional limitation of REIDC memories, however, is the weak oscillator strength of their optical transitions, which leads to low absorption and modest achievable Rabi frequencies, typically from 0.1 to a few MHz~\cite{businger_optical_2020, corrielli_integrated_2016}. This limits the efficiency of the coherent control pulses (CPs) used to achieve on-demand quantum storage, and therefore the storage efficiency and the temporal multimode capacity. As a result, achieving efficient control over a large memory bandwidth requires substantially high optical power, potentially compromising memory performances or difficult to reach at the required wavelength.


Most QM demonstrations have used bulk crystals addressed by free-space optics, which trades off achievable Rabi frequencies and field uniformity over the crystal length and against field uniformity. This compromise can be circumvented using multi-pass configurations \cite{rakonjac_entanglement_2021} and cavities \cite{jobez_cavity-enhanced_2014, feldmann_cavity-enhanced_2025, afzelius_impedance-matched_2010}. Integrated optics is a promising solution in this context \cite{labonte_integrated_2024, zhou_photonic_2023}. Beyond the potential for miniaturisation and scalability, it offers a fundamental advantage for coherent optical control, by maintaining a strong light confinement over the entire interaction length.

In this work, we quantify the benefits of using optical waveguides for achieving efficient control of REI ensembles. We model the spatially averaged transfer efficiency $\langle\eta_T\rangle$ of chirped CPs in waveguide and free-space geometries, using complex hyperbolic secant (CHS) pulses~\cite{silver_selective_1985}. With this model, we evaluate how waveguides, by confining light within a small and constant modal cross section, give access to small mode radii beyond the practical reach of free-space optics, while keeping the Rabi frequency uniform~\cite{corrielli_integrated_2016, chan_crystalline_2025}, which is particularly useful for the coherent control of ion ensembles. Applying this model to three extensively studied solid-state QM systems exhibiting various bandwidths and oscillator strengths (Eu$^{3+}$:Y$_2$SiO$_5$ (YSO), Pr$^{3+}$:YSO and $^{171}$Yb$^{3+}$:YSO), we explore how confinement shifts the CPs toward small mode cross sections, inaccessible to bulk optics, and in particular its effect on the temporal multiplexing capacity. For clarity, the main notations used throughout this work are summarised in App.~\ref{app:notations}.

\section{Modelling control pulses}\label{sec:cpmodel}

Coherently transferring atomic population between energy states over a defined bandwidth is a required operation in many QM protocols. Resonant $\pi$-pulses provide the simplest population inversion and are still widely involved in many QM protocols as a preliminary experimental method when the addressed bandwidth is modest. They are, however, highly demanding in terms of Rabi frequency, especially for large memory bandwidths, and sensitive to detuning, to intensity variations and to field uniformity~\cite{seze_coherent_2005,wesenberg_robust_2003}. Adiabatic frequency-chirped pulses partially lift this constraint. They consist in sweeping the instantaneous frequency across a selected spectral range, enabling robust population transfer over this region. Unlike resonant $\pi$-pulses, they can efficiently address an inhomogeneously broadened ensemble, provided that the frequency sweep is slow enough compared with the squared Rabi frequency~\cite{silver_selective_1985}. The spectral range over which population is inverted is set by the frequency sweep range of the CP rather than by the Rabi frequency. The Rabi frequency in turn sets the transfer efficiency: for a given sweep rate, the higher the Rabi frequency, the more adiabatic the transfer. Efficient broadband transfer is thus possible at moderate Rabi frequencies, provided that the sweep is slow enough (Sec.~\ref{CHS pulse subsection}).

Among adiabatic frequency-chirped pulses we chose to focus on the CHS pulse, introduced by Silver \textit{et al}~\cite{silver_selective_1985}, which admits a fully analytical transfer efficiency. This choice is further discussed in App.~\ref{app:pulseshape}. The following section summarises the properties of the CHS pulse and describes the framework used throughout this study.

\subsection{CHS pulses and population inversion efficiency}\label{CHS pulse subsection}

\begin{figure*}[t]
    \centering
    \includegraphics[width=\linewidth]{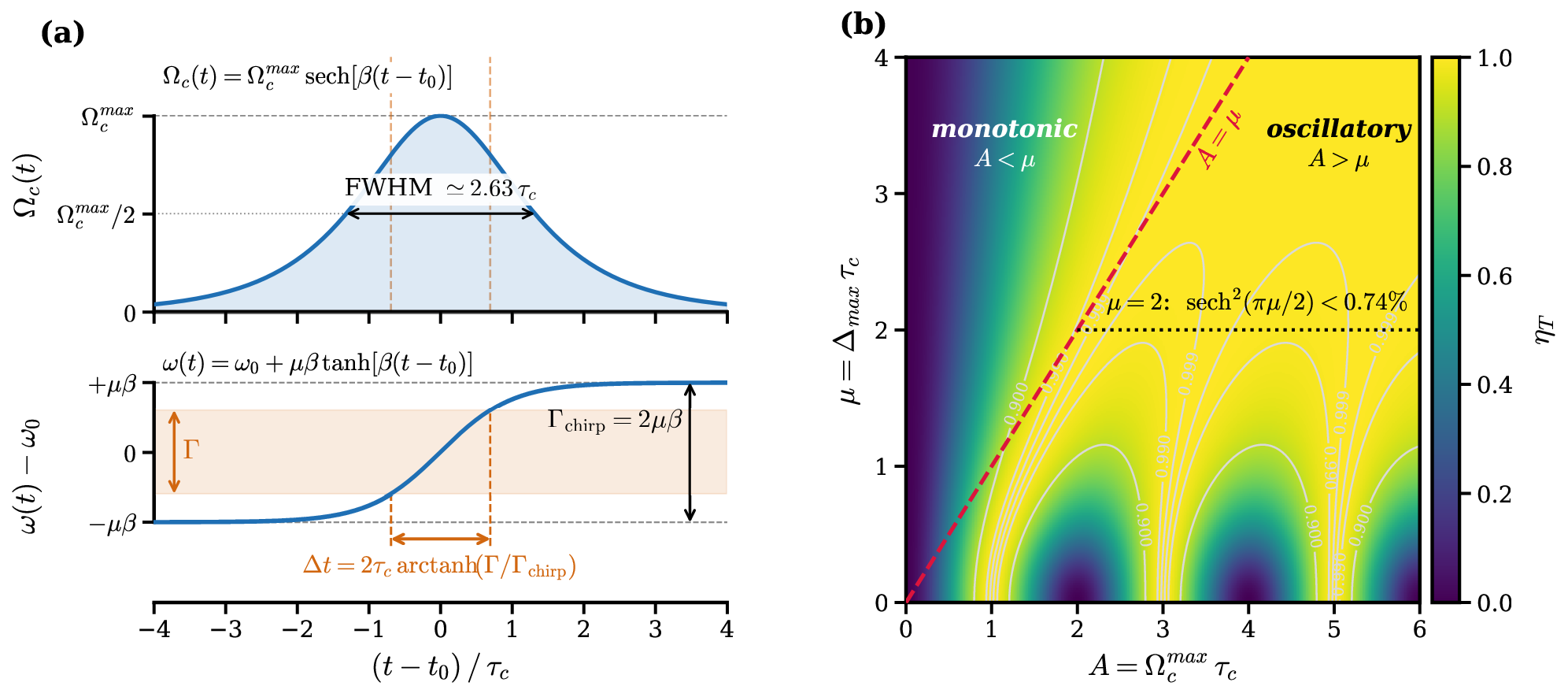}
    \caption{(a) CHS-type pulse, illustrating Eqs.~(\ref{Rabi_def}) and~(\ref{chirp_def}). $\Delta t$ (Eq.~(\ref{eq:delta t})) is the time over which the chirp sweeps across the band $\Gamma$. (b) Transfer efficiency (Eq.~\eqref{eq:transfer_simp}) in the $(A,\mu)$ plane at resonance $\Delta\omega=0$, with $A=\Omega_c^\mathrm{max}\tau_c$ and $\mu=\tau_c\Gamma_\mathrm{chirp}/2$. The dashed red line marks the boundary $A=\mu$ between the monotonic and oscillatory regimes; above the dotted black line $\mu=2$, the oscillations have a negligible effect on the efficiency.}
    \label{fig:CHS pulse}
\end{figure*}

We aim at inverting an atomic population in a two-level inhomogeneously broadened optical transition of central resonance frequency $\omega_0$, over a frequency band $\Gamma$. CHS pulses are defined by their complex electric field amplitude: 
\begin{equation} 
E(t)\,e^{i\phi(t)} = E(t_0)\,\bigl(\mathrm{sech}[\beta(t-t_0)]\bigr)^{1-i\mu}, \label{eq:field} 
\end{equation} 
with $t_0$ the time at which the pulse is centred, $\phi(t)$ its phase, $\tau_c=1/\beta$ the characteristic duration of the pulse and $\mu$ a real constant setting the chirp amplitude \mbox{$\Gamma_\mathrm{chirp}=2\mu\beta$}. 
Throughout this study, $\Gamma_\mathrm{chirp}$ is externally fixed, with $\beta$ as the main varying parameter. The associated Rabi frequency $\Omega_c$ and instantaneous laser frequency $\omega$ are given by: 
\begin{align} 
\Omega_c(t) &= \Omega_c^\mathrm{max}\,\mathrm{sech}[\beta(t-t_0)], \label{Rabi_def}\\ \omega(t)   &= \omega_0+\mu\beta\tanh[\beta(t-t_0)], \label{chirp_def} 
\end{align} 
where $\Omega_c^\mathrm{max}$ is the maximal Rabi frequency. $\Omega_c^\mathrm{max}$, $\beta$ and $\omega(t)$ are expressed in rad\,s$^{-1}$. A typical example of such a pulse is illustrated in Fig.~\ref{fig:CHS pulse}(a).

According to \cite{silver_selective_1985}, solving the Bloch-Riccati equation yields the state swapping (also called transfer) efficiency $\eta_T $ at a given detuning $\Delta\omega$:

\begin{widetext}
\begin{multline}\label{eq:transfert equation analytique}
    \eta_T (\Delta\omega) = \frac{1}{2}\left[1-\tanh\pi\left(\frac{\Delta\omega}{2\beta}-\frac{\mu}{2}\right)\tanh\pi\left( \frac{\Delta\omega}{2\beta}+\frac{\mu}{2}\right) \right.\\
 \left. -\cos\left\{ \pi\left[\left(\frac{\Omega_c^{\mathrm{max}}}{\beta}\right)^2-\mu^2 \right]^{1/2}\right\}\text{sech}\pi\left(\frac{\Delta\omega}{2\beta}+\frac{\mu}{2}\right)\text{sech}\pi\left(\frac{\Delta\omega}{2\beta}-\frac{\mu}{2}\right)\right]
\end{multline}
\end{widetext}

which can be simplified into: 
\begin{equation}\label{eq:transfer_simp}
    \eta_T (\Delta\omega)  = \frac{\cosh\left(\pi\mu\right)-\cos\left(\pi\sqrt{A^2-\mu^2}\right)}{\cosh\left(\pi\mu\right)+\cosh\left(\pi\Delta\omega\,\tau_c\right)}
\end{equation}

with $A = \Omega_c^{\mathrm{max}} \times \tau_c$.

Figure~\ref{fig:CHS pulse}(b) shows $\eta_T(\Delta\omega=0)$ in the $(A,\mu)$ plane. The sign of $A^2-\mu^2$ determines the nature of the regime, with the diagonal $A=\mu$ acting as the separation. In the region $A<\mu$, we can rewrite \mbox{$\cos\left(\pi\sqrt{A^2-\mu^2}\right) = \cosh\left(\pi\sqrt{\mu^2-A^2}\right)$}. As a consequence, the transfer efficiency $\eta_T(\Delta\omega)$ increases monotonically with $A$. Conversely, the region $A>\mu$ corresponds to an oscillatory regime. The parameter $\mu$ governs the amplitude of the oscillations: when $\mu>2$ ($\mathrm{sech}^2(\pi\mu/2)<0.74\%$), they are negligible and the efficiency is independent of the exact value of $A$; below, $\eta_T$ oscillates with respect to $A$. A more detailed analysis can be found in App.~\ref{app:CHS plane}. In this study, all transfer efficiencies are calculated using Eq.~\eqref{eq:transfer_simp}.


%
In the following, we consider the spatial variations of the optical beams in both the free-space and waveguide configurations. They are treated as Gaussian modes, characterised by their radius at waist $w_0$, defined at $1/e^2$ of the intensity and located at $z_0$ and their Rayleigh length $z_R=\pi n w_0^2/\lambda$, with $n$ the refractive index of the medium. The beam radius propagation is defined in the different configurations: 

\begin{equation}
    w(z) = 
    \begin{cases}
        w_0\sqrt{1+\left(\frac{z-z_0}{z_R}\right)^2 } & \text{Bulk}\\
        w_0 & \text{Waveguide}
    \end{cases}
\end{equation} 
We suppose that the beam is focused at the centre of the crystal, such that $z_0=0$ and $-L/2\leq z\leq L/2$, with $L$ the length of the crystal. In the case of a waveguide, we suppose a ridge of square cross section with side $s$ and approximate $w_0=s/2$: about 90\% of the power of the corresponding Gaussian mode then lies within the core, the remainder being carried by the evanescent tails. The fundamental mode of such a ridge is not strictly Gaussian, so that the efficiencies computed in the guided geometry are approximations in this respect (App.~\ref{app:calibration}).

\subsection{Geometric considerations}\label{waveguide model}

\begin{figure*}[t]
    \centering
    \includegraphics[width=\linewidth]{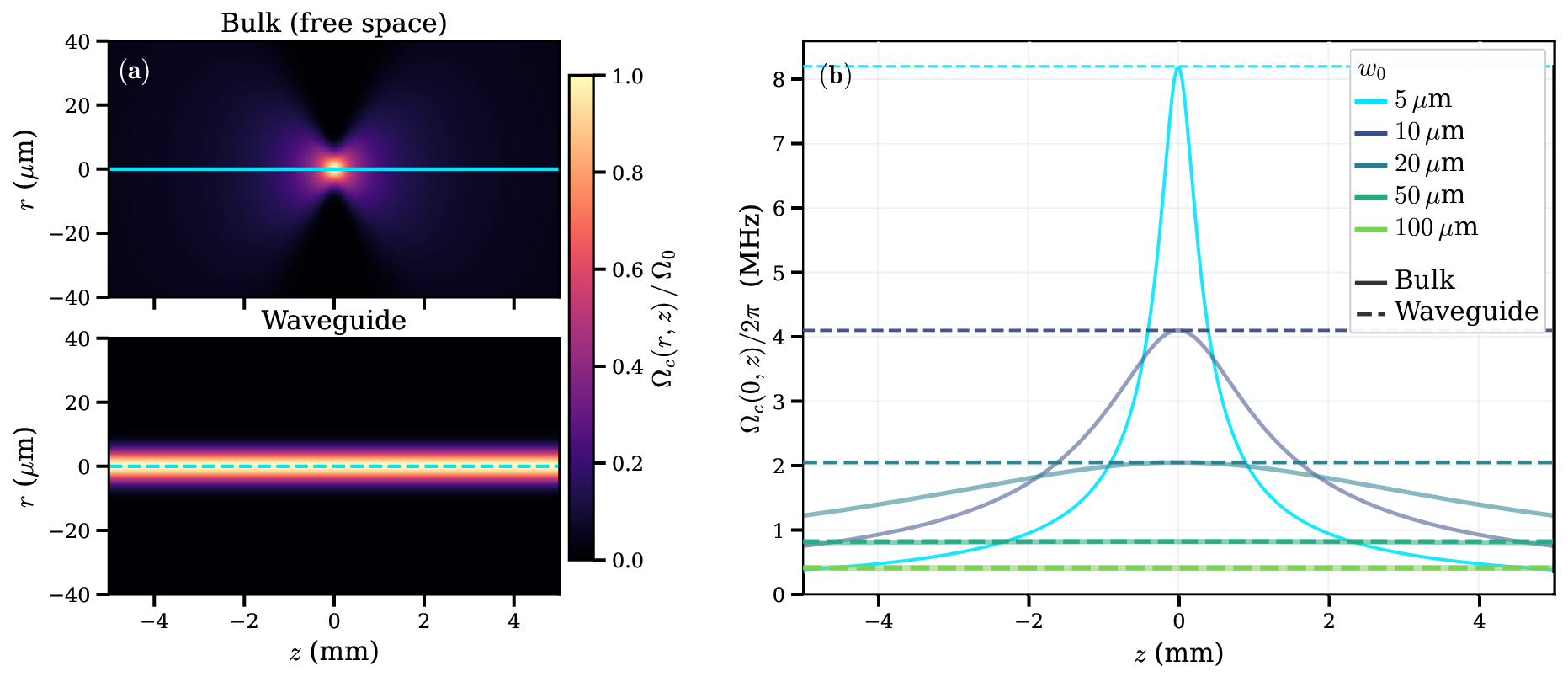}
    \caption{Radial distribution of the Rabi frequency along a crystal of Pr$^{3+}$:YSO ($\lambda=606$~nm, $n=1.79$, $L=10$~mm) at fixed optical power $P=8.5$~mW, $\alpha_{\mathrm{loss}} = 0$. (a) $\Omega_c(r,z)$ calculated using Eq.~(\ref{eq:rabigeom}) in the bulk (top) and waveguide (bottom) geometries at the same waist $w_0=5~\mu$m, both panels sharing the same colour scale normalised to $\Omega_0$. The full and dashed cyan lines mark the on-axis slices displayed in (b). (b) On-axis Rabi frequency $\Omega_c(0,z)/2\pi$ for several waists $w_0$, in bulk (full lines) and lossless waveguide (dashed lines).}
    \label{fig:rabi distrib map}
\end{figure*}

We consider the peak Rabi frequency $\Omega_c$ (noted $\Omega_c^{\mathrm{max}}$ in Eq.~\eqref{Rabi_def}) in the volume of the crystal using cylindrical symmetry ($r,z$), with $r$ the radial coordinate :


\begin{equation}
    \Omega_c(r, z) = \Omega_0\frac{w_0}{w(z)}\exp\left(-\frac{r^2}{{w}^2(z)}\right)\underbrace{\exp\left(-\frac{\alpha_\mathrm{loss}(z+\frac{L}{2})}{2}\right)}_{\text{waveguide only}}
    \label{eq:rabigeom}
\end{equation}
$\Omega_0$ is related to the optical power $P$ (applied at the crystal input face $z = -L/2$), through the relation: 
\begin{equation}
    \Omega_0 \propto E_0 \propto \frac{\sqrt{P}}{\sqrt{n}w_0}
    \label{eq:rabiscale}
\end{equation}

In Eq.~\eqref{eq:rabigeom} we introduce a linear loss factor $\alpha_\mathrm{loss}$ ($\text{dB cm}^{-1}$) to account for possible propagation losses; this term is discussed in Sec.~\ref{sec:alpha_loss}. In the following, and unless explicitly stated otherwise, we take $\alpha_\mathrm{loss}=0$.

To illustrate the spatial distribution of the Rabi frequency, we consider $\lambda=606$~nm, corresponding to the $^3$H$_4(0)$--$^1$D$_2(0)$ transition of Pr$^{3+}$ in YSO, a system extensively studied for QM applications and treated in detail in Sec.~\ref{sec:PrYSO case}. We consider a refractive index $n=1.79$, a sample length $L=10$~mm and an optical power $P=8.5$~mW.

Figure~\ref{fig:rabi distrib map}(a) maps $\Omega_c(r,z)/\Omega_0$ along the crystal for $w_0=5~\mu$m, in the bulk (top) and waveguide (bottom) configurations. In the bulk geometry, the Rabi frequency is maximal at the waist and decreases along $z$ on both sides as the beam expands, while the radial distribution widens. In the waveguide, the radial distribution is identical at every $z$.

Figure~\ref{fig:rabi distrib map}(b) shows the on-axis Rabi frequency $\Omega_c(0,z)/2\pi$ for $w_0$ between 5 and $100~\mu$m, in the bulk (full lines) and lossless waveguide ($\alpha_\mathrm{loss}=0$, dashed lines) geometries. For small waists, $z_R$ is much shorter than the crystal length, which leads to a significant beam divergence along the crystal. For exemple for $w_0=5~\mu$m, the beam radius reaches $108~\mu$m at the crystal input and output faces. This results in a drop of the on-axis Rabi frequency, from 8.2~MHz in the center of the crystal to 0.38~MHz ($0.046\,\Omega_0$) at the faces (light blue curve). For larger waists, such as $w_0=50~\mu$m, the distribution is nearly flat over the crystal, but the Rabi frequency is lower, with a maximum of 0.82~MHz. This is why in experiments with bulk samples, the beam waists are typically in the 50--100~$\mu$m range for crystals around 5--12~mm long. Achieving MHz-range Rabi frequencies therefore requires high optical power, which can be detrimental to QM performance and/or challenging from a technical standpoint (see discussions on Sec.~\ref{sec:discussions}).

In the waveguide however, the mode radius remains constant along the propagation and only depends on the structure's cross section. This enables higher and more uniform Rabi frequencies throughout the sample. A Rabi frequency enhancement has already been measured in the laser-written Pr$^{3+}$:YSO waveguide of Ref.~\cite{corrielli_integrated_2016}, which reports a 6.3 time increase in comparison to adressing a bulk sample from same crystal by focusing at similar waist. In comparison with our model, applying Eq.~\eqref{eq:rabigeom} to the same configuration case gives a factor of 5.96 (see App.~\ref{app:calibration}).

\subsection{Spectral and spatial averaging}\label{sec:averaging}

The transfer efficiency $\eta_T$ depends on the Rabi frequency (Eq.~\eqref{eq:transfert equation analytique}), which, as shown above, may vary along the propagation through the crystal. We therefore estimate an average efficiency that accounts for these variations. 

We consider a CP with a chirp excursion $\Gamma_\mathrm{chirp}$ and characterised by its optical mode, indexed $c$. The volume over which the transfer efficiency has to be spacially averaged is not necessarily the volume of the control mode: in a QM experiment, only the ions that would be able to interact with the input photon to be stored need to be addressed. These ions are distributed over the input mode (indexed $i$). We assume both the control and the input modes to be defined as Gaussian optical beams, following the description of Sec.~\ref{waveguide model}. Each beam is characterised by its waist radius $w_0^{c,i}$, Rayleigh length $z_R^{c,i}$ and beam radius $w^{c,i}(z)$.

We define a spatially averaged transfer efficiency $\langle \eta_T \rangle$, in which $\eta_T$ is evaluated at the local Rabi frequency of the control mode $\Omega_c(r,z)$ and weighted by the intensity distribution of the input mode, 
\begin{equation}
    I_{i}(r,z) = \left(\frac{w_0^i}{w_i(z)}\right)^{2} e^{-2r^2/w_i(z)^2},
    \label{eq:input}
\end{equation}

and normalised at each transverse slice of the crystal, as in Ref.~\cite{chen_efficient_2025}. Therefore, each slice carries the same weight, and $\langle\eta_T\rangle$ is calculated as: 
\begin{widetext}
\begin{equation}
\langle\eta_T\rangle = \frac{1}{L}\int_{-L/2}^{L/2}\frac{\int_{0}^{+\infty} \Bigl \langle\eta_T\big(\Omega_c(r,z)\big)\Bigl\rangle_{spectral}\,I_i(r,z)\,2\pi r\,\mathrm{d}r}{\int_{0}^{+\infty} I_i(r,z)\,2\pi r\,\mathrm{d}r}\,\mathrm{d}z
    \label{eq;spaceeta}
\end{equation}
\end{widetext}
with $\Bigl \langle\eta_T\big(\Omega_c(r,z)\big)\Bigl\rangle_{spectral}$, the spectrally-averaged transfer efficiency defined as: 
\begin{equation}
\Bigl \langle\eta_T\big(\Omega_c(r,z)\big)\Bigl\rangle_{spectral} = \frac{\int \eta_T\big(\Omega_{c},\Delta\omega\big)\rho(\Delta\omega)\mathrm{d}\Delta\omega}{\int \rho(\Delta\omega)\mathrm{d}\Delta\omega}
\label{eq:spectralavg}
\end{equation}

by introducing $\rho(\Delta\omega)$, the normalised spectral density of the sub-ensemble of ions addressed by the input mode. The precise form depends on the QM storage protocol (specified for the SW-AFC in Sec.~\ref{sec:swafc}). 


\subsection{Comparison of $\langle\eta_T\rangle$ between bulk and waveguide}\label{sec:ordering}

 In the following, we suppose that $w_0^c=w_0^i=w_0$ and $\alpha_{loss}=0$. Introducing the reduced radial coordinate $u=r/w(z)$, the components of Eq.~\eqref{eq;spaceeta} can
be rewritten as:
\begin{align*}
    &\Omega_c(u,z) = \Omega_0\,g(z)\,e^{-u^2}\qquad \text{with}\,\,\, g(z) = w_0/w(z)\\
    &I_i(u,z) = g^2(z)\,e^{-2u^2}\\
    &2\pi r\,\mathrm{d}r = 2\pi w_0^2 g^{-2}(z)\,u\,\mathrm{d}u
\end{align*}

such that $I_i(u,z)\,2\pi r\,\mathrm{d}r = 2\pi w_0^2\,u\,e^{-2u^2}\,\mathrm{d}u$. Eq.~\eqref{eq;spaceeta} therefore becomes: 
\begin{multline}
\langle\eta_T\rangle = \frac{1}{L}\int_{-L/2}^{L/2}\!\!\mathrm{d}z \\
\times\int_0^{\infty}\!\! 4u\,e^{-2u^2}\,
\Big\langle\eta_T\!\left(\Omega_0\,g(z)\,e^{-u^2}\right)\Big\rangle_{\!
\mathrm{spectral}}\,\mathrm{d}u .
\label{eq:reduced}
\end{multline}

The difference between the two configurations resides in $g(z)$. For waveguides, $g(z)= 1$ is constant whereas for the bulk $g(z) \leq 1$ by definition. Whenever $\eta_T$ increases monotonically with the Rabi frequency, the integrand of Eq.~\eqref{eq:reduced} is therefore larger in the guided geometry at every $z$ and every $u$, hence the relation
\begin{equation}
\langle\eta_T\rangle_{\mathrm{waveguide}} \;\geq\;
\langle\eta_T\rangle_{\mathrm{free\ space}} 
\label{eq:ordering}
\end{equation}
with equality reached only when the free-space beam no longer diverges over the length of crystal. The Eq.~\eqref{eq:ordering} is independent of the pulse's temporal shape, as long as its transfer efficiency $\eta_T$ increases with the local Rabi frequency. For CHS pulses, the relationship is verified in the monotonic regime $A<\mu$ discussed in Sec.~\ref{CHS pulse subsection} and App.~\ref{app:CHS plane}. In the oscillatory regime, Eq.~\eqref{eq:ordering} is in principle violated but as long as $\mu >2$, it is still valid, as oscillations are negligible.

\section{Temporal multiplexing in SW-AFC memories}\label{sec:swafc}

\begin{figure}
    \centering
    \includegraphics[width=\linewidth]{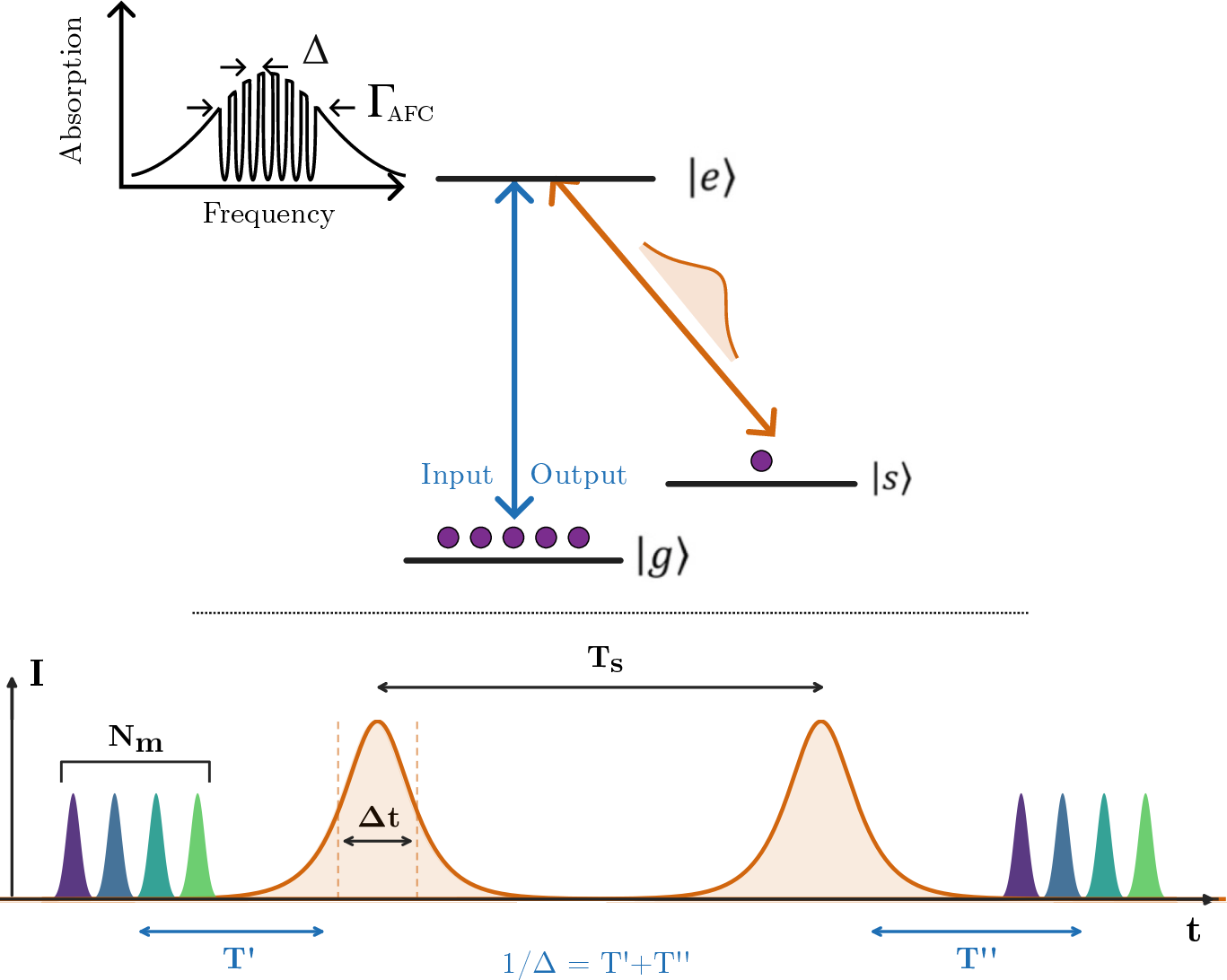}
    \caption{(top) The AFC is characterised by a comb structure of periodicity $\Delta$ and comb bandwidth $\Gamma_\mathrm{AFC}$ on the $|g\rangle$--$|e\rangle$ transition; the CPs (orange) address the $|e\rangle$--$|s\rangle$ transition. (bottom) Chronogram of the SW-AFC sequence: $N_m$ input modes (coloured pulses) are absorbed into the comb; the first CP, of duration $\Delta t$, transfers the population to the storage (hyperfine) level for a time $T_s$, and the second one transfers it back before re-emission. Figure adapted from~\cite{ortu_multimode_2022}.}
    \label{fig:SWAFC_params}
\end{figure}

In an AFC memory, an input photon is absorbed in the inhomogeneously broadened optical transition $|g\rangle$--$|e\rangle$, shaped as a spectral periodic comb of period $\Delta$ over a bandwidth $\Gamma_\mathrm{AFC}$, and is re-emitted as an echo after a fixed delay $1/\Delta$ (see Fig.~\ref{fig:SWAFC_params}, top). An on-demand storage is achieved using the SW-AFC protocol, impling a third level $|s\rangle$, generally a ground-state hyperfine level which is emptied of population during the preparation step. During the storage process, two optical CPs resonant with the $|e\rangle$--$|s\rangle$ transition are sent into the system~\cite{afzelius_impedance-matched_2010}: a first pulse transfers the population from $|e\rangle$ to $|s\rangle$ for storage over a time $T_s$, and a second pulse transfers it back from $|s\rangle$ to $|e\rangle$ before the echo is emitted at $t=T_s+1/\Delta$~\cite{minar_spin-wave_2010} (Fig.~\ref{fig:SWAFC_params}, bottom).

The total storage efficiency can be written as the product of different terms:
\begin{equation}
\eta_{\mathrm{tot}} = \eta_{\mathrm{AFC}}\,\eta_T^{2}\,\eta_C ,
\label{eq:etatot}
\end{equation}
where $\eta_{\mathrm{AFC}}$ is the AFC echo efficiency, which depends on the optical depth and comb shape, $\eta_C$ accounts for both the optical and spin decoherence occurring during the storage, and $\eta_T$ is the efficiency of one CP. In this study, we focus on $\eta_T$; $\eta_\mathrm{AFC}$ and $\eta_C$ are not modelled, and we therefore do not consider decoherence effects. In the same way, we consider that optical losses only lead to a depletion of the CP. 
In experiments, the comb parameters (e.g., the comb finesse) are typically optimized for a given crystal length and total absorbance to maximize $\eta_\mathrm{AFC}$. Throughout this work, we assume that this optimization is performed independently for each value of $L$, so that the comparison isolates the contribution of the CPs. These considerations are discussed in Sec.~\ref{sec:discussions}.

The transfer efficiency is calculated over the bandwidth $\Gamma=\Gamma_\mathrm{AFC}$: the ions to be inverted are all those that may have absorbed the input photon, i.e.\ the ions of the comb teeth over the whole comb bandwidth. We assume that the input photon occupies the whole comb bandwidth, so that the spectral density of Eq.~\eqref{eq:spectralavg} reads
\begin{equation}
  \rho(\Delta\omega)=\mathbb{1}\left(|\Delta\omega|\leq\Gamma_\mathrm{AFC}/2\right).
  \label{eq:rho_wo_input}
\end{equation}

While we restrict this study to the SW-AFC protocol, the spatial average $\langle\eta_T\rangle$ (Eq.~\eqref{eq;spaceeta}) depends on the protocol only through the spectral density $\rho(\Delta\omega)$ of the ions to be inverted. Our analysis could therefore be applied to other protocols relying on adiabatic population transfer over an inhomogeneously broadened line, such as ROSE~\cite{damon_revival_2011} or NLPE~\cite{ma_elimination_2021}, by substituting their own $\rho(\Delta\omega)$.

\label{sec:multiplexing}%
To estimate the required CP duration, we set a threshold efficiency $\eta_{\mathrm{th}}=0.9$, which corresponds to 0.81 for the pair of CPs. We define $\tau_c^{\eta}$ to be the minimum pulse duration for which $\langle\eta_T\rangle$ reaches $\eta_{\mathrm{th}}$. Since $\langle\eta_T\rangle$ increases monotonically with $\tau_c$ in the $A< \mu$ regime, $\tau_c^{\eta}$ is unique.

The CP must invert all the ions that may have absorbed the photon over the whole comb bandwidth $\Gamma_\mathrm{AFC}$. We set the chirp excursion to be larger than the AFC bandwidth, i.e.\ $\Gamma_\mathrm{chirp}=1.2\,\Gamma_\mathrm{AFC}$, to ensure a good inversion over the whole spectral region of interest (see App.~\ref{app:tcfloor} for more details). Once this margin is fixed, $\mu=\tau_c\Gamma_\mathrm{chirp}/2$ is set by $\tau_c$ alone. Additionnaly, we also fix the condition $\mu>2$ to stay in the non-oscillatory regime (Sec.~\ref{CHS pulse subsection}). This gives a lower bound to $\tau_c$:
\begin{equation}\label{eq:tau_floor}
  \tau_c \;\geq\; \frac{4}{\Gamma_{\text{chirp}}}
  \;\equiv\; \tau_{c,\,\text{floor}} .
\end{equation}
The CP characteristic duration used in the following is therefore the larger of the two:
\begin{equation}\label{eq:taumin}
  \tau_c^{\min}=\max\left\{\tau_c^{\eta},\ \tau_{c,\text{floor}}\right\}.
\end{equation}

In the SW-AFC protocol, we define the temporal multiplexing capacity $N_m$ as the number of input modes that can be stored taking into account the CPs durations and the rephasing time $1/\Delta$. Each input mode must be bandwidth-limited to the comb bandwidth: by the Nyquist--Shannon criterion, its duration must exceed $2/(\Gamma_\mathrm{AFC}/2\pi)$; here we take the usual value of $2.5/(\Gamma_\mathrm{AFC}/2\pi)$~\cite{ortu_multimode_2022}. The first CP must be applied within $1/\Delta$, so that the time remaining constitutes the available window for the input modes.
Using the characteristic time $\tau_c$ of the CHS pulse, we can estimate $\Delta t$, the time during which the instantaneous frequency $\omega(t)$ (Eq.~\eqref{chirp_def}) lies within the comb, i.e.\ in $[-\Gamma_\mathrm{AFC}/2$, $+\Gamma_\mathrm{AFC}/2]$ (Fig.~\ref{fig:CHS pulse}(a)). Solving $\omega(t)-\omega_0=\pm\Gamma_\mathrm{AFC}/2$ with Eq.~\eqref{chirp_def} gives:


\begin{equation}
\label{eq:delta t}
    \Delta t = 2\,\tau_c\,\mathrm{arctanh}\left(\frac{\Gamma_{\mathrm{AFC}}}{\Gamma_{\text{chirp}}}\right)\simeq 2.4\,\tau_c.
\end{equation}
We can therefore estimate the maximum number of input modes that can be stored (i.e. when $\tau_c = \tau_c^{\min}$):
\begin{equation}\label{eq:nmdef}
  N_m \;\simeq\; \max \left\{ 0, \;
  \left( \frac{1}{\Delta} - 2.4\,\tau_c^{\min} \right)
  \cdot \frac{\Gamma_{\mathrm{AFC}}/2\pi}{2.5} \right\},
\end{equation}
The maximum function prevents any mode to be stored when the CP is longer than the delay $1/\Delta$. Eq.~\eqref{eq:nmdef} is a slight overestimate, as the transfer is not instantaneous and finite optical and spin coherence times are not included here. More detailed treatments can be found in Refs.~\cite{ortu_multimode_2022, chen_efficient_2025}.

\section{Application of the model: the case of P\lowercase{r}$^{3+}$:YSO}\label{sec:PrYSO case}


In this section, we quantify the effect of beam propagation in a bulk and a waveguide configuration both on the transfer efficiency $\langle\eta_T\rangle$ (Eq.~\eqref{eq;spaceeta}) and on the optical power required to enable temporal multiplexing ($N_m\geq2$). We use parameters from well-characterised Pr$^{3+}$:YSO QMs~\cite{ortu_multimode_2022}: the reference values of Table~\ref{tab:AFC data} give the experimentally attainable Rabi frequency, at a given optical power and beam waist, and the memory bandwidth. These parameters are used as inputs in our model based on the analytical treatment of CHS pulses.

The Rabi frequency of Table~\ref{tab:AFC data} is measured at $w_{0,\mathrm{ref}}=100~\mu$m. We extrapolate the Rabi frequency at the smaller mode radii considered here using Eq.~\eqref{eq:rabiscale}, and show in App.~\ref{app:calibration} that this extrapolation is consistent with the Rabi frequency measured in the Pr$^{3+}$:YSO waveguide of Ref.~\cite{corrielli_integrated_2016}. Unless stated otherwise, we consider a crystal length $L=10$~mm, representative of the crystals used in the experiments on which our reference parameters are based (5 to 12.5~mm, Refs.~\cite{ortu_multimode_2022,chen_efficient_2025,businger_optical_2020}).
 
\begin{table}[t]
\caption{\label{tab:AFC data} AFC and CP reference values for Pr$^{3+}$:YSO, Eu$^{3+}$:YSO and $^{171}$Yb$^{3+}$:YSO. $\Omega_\mathrm{ref}$ and $w_{0,\mathrm{ref}}$ are the reference values used to calculate $\Omega_0(w_0)$.}
\begin{ruledtabular}
\begin{tabular}{lcccccc}
\textrm{System} &
\multicolumn{3}{c}{\textrm{AFC parameters}} &
\multicolumn{3}{c}{\textrm{CP reference values}} \\
\cline{2-4}\cline{5-7}
 & $\lambda$ & $1/\Delta$ & $\Gamma_{\text{AFC}}/2\pi$
 & $P$ & $\Omega_{\text{ref}}/2\pi$ & $w_{0,\text{ref}}$ \\
 & (\si{\nano\meter}) & (\si{\micro\second}) & (\si{\mega\hertz})
 & (\si{\milli\watt}) & (\si{\mega\hertz}) & (\si{\micro\meter}) \\
\colrule
Pr$^{3+}$:YSO\footnotemark[1]                 & 606 & 25 & 4   & 8.5 & 0.410 & 100 \\
Eu$^{3+}$:YSO\footnotemark[2]                 & 580 & 30 & 1.5 & 385 & 0.532 & 60  \\
$^{171}$Yb$^{3+}$:YSO\footnotemark[3] & 980 & 5  & 100 & 300 & 2     & 150 \\
\end{tabular}
\end{ruledtabular}
\footnotetext[1]{Reference~\onlinecite{ortu_multimode_2022}.}
\footnotetext[2]{Reference~\onlinecite{chen_efficient_2025}.}
\footnotetext[3]{Reference~\onlinecite{businger_optical_2020}.}
\end{table}


\subsection{Temporal multiplexing in Pr$^{3+}$:YSO}\label{sec:prysomux}

\par
\begin{figure*}[t]
    \centering
    \includegraphics[width=\linewidth]{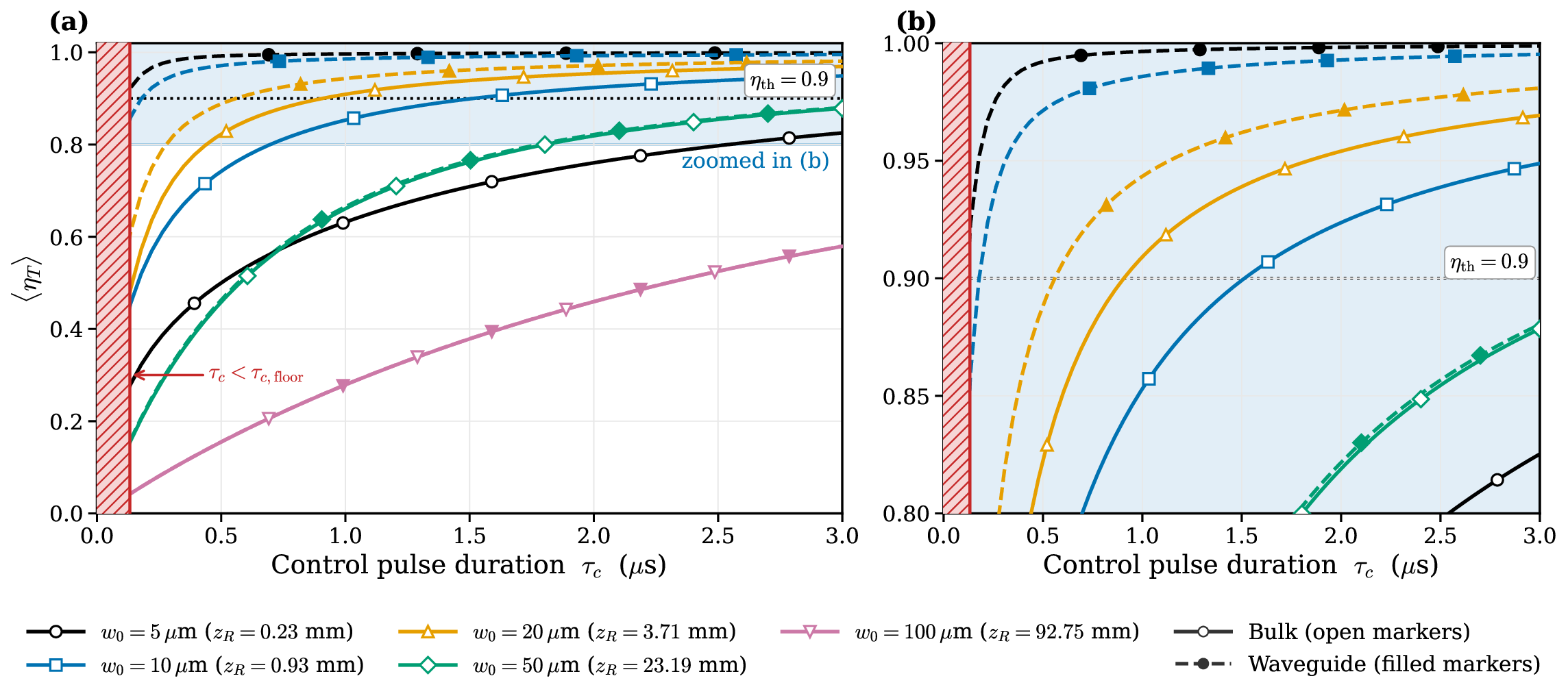}
        \caption{(a) Spatially averaged transfer efficiency $\langle\eta_T\rangle$ with respect to the CP duration $\tau_c$ in bulk (full lines; open markers) and waveguide (dashed lines; filled markers) geometries, for various beam waists $w_0$ in Pr$^{3+}$:YSO ($\lambda=606$~nm, $n=1.79$, $L=10$~mm, $P=8.5$~mW). (b) Zoom on $\langle\eta_T\rangle\geq0.8$. The dotted line marks $\eta_\mathrm{th}=0.9$ and the shaded region $\tau_c<\tau_{c,\mathrm{floor}}$.}
    \label{fig:etavstau}
\end{figure*}

Figure~\ref{fig:etavstau} shows $\langle\eta_T\rangle$ with respect to the CP duration $\tau_c$ in Pr$^{3+}$:YSO at $P=8.5$~mW, in the bulk (full lines, open markers) and waveguide (dashed lines, filled markers) geometries, for $w_0$ ranging from 5 to $100~\mu$m. The dotted line marks the threshold $\eta_\mathrm{th}=0.9$, and the shaded region $\tau_c<\tau_{c,\mathrm{floor}}$ (Sec.~\ref{sec:swafc}), which we consider non accessible here. In both geometries, the evolution of $\langle\eta_T\rangle$ with $\tau_c$ strongly depends on the waist radius. The intersection of each curve with $\eta_\mathrm{th}$ gives $\tau_c^\mathrm{min}$ (Eq.~\eqref{eq:taumin}), which is plotted with respect to $w_0$ in Fig.~\ref{fig:tauc_nm_power}(a) (curve at $P=8.5$~mW).

In the bulk geometry, starting from the largest $w_0$, $\tau_c^\mathrm{min}$ decreases as $w_0$ is reduced, down to an optimal waist $w_0\simeq17~\mu$m, for which $\tau_c^\mathrm{min}\simeq0.91~\mu$s. Below this optimum, $\tau_c^\mathrm{min}$ increases again, up to $5.6~\mu$s at $w_0=5~\mu$m: the Rabi frequency at the waist is higher, but due to the beam divergence, the field is less uniform along the crystal. In the waveguide geometry, $\tau_c^\mathrm{min}$ decreases as $w_0$ decreases, from $0.56~\mu$s at $w_0=20~\mu$m to $\tau_{c,\mathrm{floor}}=0.133~\mu$s at $w_0=5~\mu$m. At large waists ($w_0=50$ and $100~\mu$m, for which $z_R>L$), the bulk and waveguide curves coincide.

This behaviour can be understood from Eq.~\eqref{eq:reduced}. In free space, the optimal waist results from a trade-off between focusing, which increases the Rabi frequency at the waist as $\Omega_0\propto1/w_0$, and divergence, which reduces it along the crystal through $g(z)=w_0/w(z)$, all the more as $w_0$ is small since $z_R\propto w_0^2$. In a waveguide, there is no divergence, so that $g(z)=1$ at every $z$: $\langle\eta_T\rangle$ depends on the mode radius only through $\Omega_0\propto1/w_0$, and is always higher than or equal to the bulk value at the same $w_0$, as stated by Eq.~\eqref{eq:ordering}.

Figure~\ref{fig:tauc_nm_power}(b) shows $N_m$ versus $w_0$, following Eq.~\eqref{eq:nmdef}. As $N_m$ decreases linearly with the fraction of the storage window $1/\Delta$ occupied by $\Delta t$ (Eq.~\eqref{eq:delta t}), it follows the opposite behaviour as $\tau_c^\mathrm{min}$: as $w_0$ decreases, $N_m$ reaches a maximum in the bulk geometry before decreasing, whereas in the waveguide, this decrease does not occur.

\subsubsection{Effect of the optical power.}

\begin{figure*}[t]
    \centering
    \includegraphics[width=\linewidth]{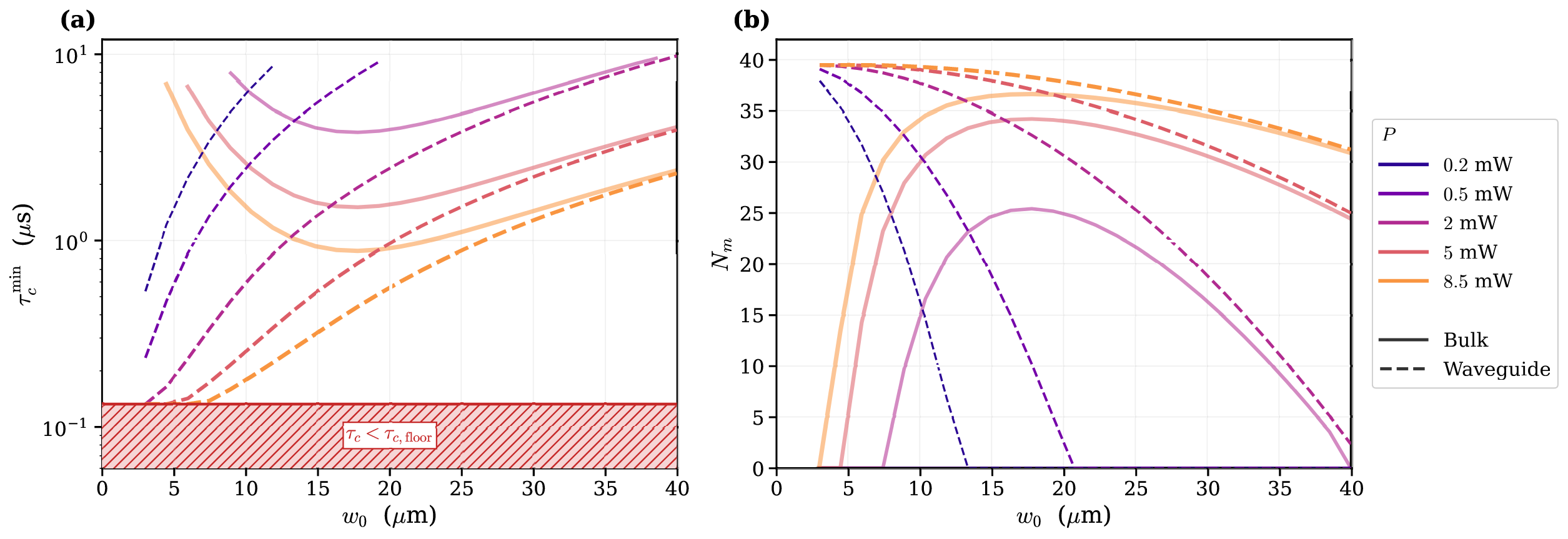}
    \caption{(a) Minimal CP duration $\tau_c^\mathrm{min}$ (log scale) and temporal multiplexing capacity $N_m$ (b) with respect to $w_0$, for several optical powers $P$ in Pr$^{3+}$:YSO, in bulk (full lines) and waveguide (dashed lines) geometries. The shaded region in (a) delimits $\tau_c<\tau_{c,\mathrm{floor}}$.}
    \label{fig:tauc_nm_power}
\end{figure*}

We extend the calculation of $\tau_c^\mathrm{min}$ and of the corresponding $N_m$ to optical powers between 0.2 and 8.5~mW (Fig.~\ref{fig:tauc_nm_power}). At $P=8.5$~mW, the bulk geometry reaches a maximum of $N_m=36$ around $w_0\simeq17~\mu$m, whereas the waveguide geometry does not reach a maximum, and can store at least $N_m=39$ modes for $w_0\leq5~\mu$m. As the optical power is reduced, $\tau_c^\mathrm{min}$ increases and $N_m$ decreases in both geometries. Consequently, the range of $w_0$ for which a storage is possible ($N_m\geq1$) becomes narrower. The difference in $N_m$ between the two geometries increases strongly as the power decreases. At $P=2$~mW, the bulk geometry reaches a maximum of about 25 stored temporal modes at the optimal waist $w_0\simeq17~\mu$m. In contrast, for the waveguide geometry no maximum is observed within the $w_0$ range considered: at the smallest waist we calculated ($w_0=5~\mu$m), the number of stored modes still reaches 39, and it would be expected to increase further for smaller $w_0$. At $P=0.5$~mW and 0.2~mW, the bulk geometry never reaches the 90\% efficiency threshold within the storage window, meaning that storage in these conditions would only be possible with a less efficient control, whereas the waveguide still stores 37 and 34 modes, respectively, at $w_0=5~\mu$m.

\subsubsection{Effect of the crystal length.} \label{sec:L scaling}Next, we consider the length of the samples. As stated in Sec.~\ref{sec:swafc}, we assume that the comb parameters are adjusted for each $L$, and only consider the effect of $L$ on the CP efficiency. We still consider no propagation losses so far ($\alpha_\mathrm{loss}=0$).

\begin{figure*}[t]
    \centering
    \includegraphics[width=\linewidth]{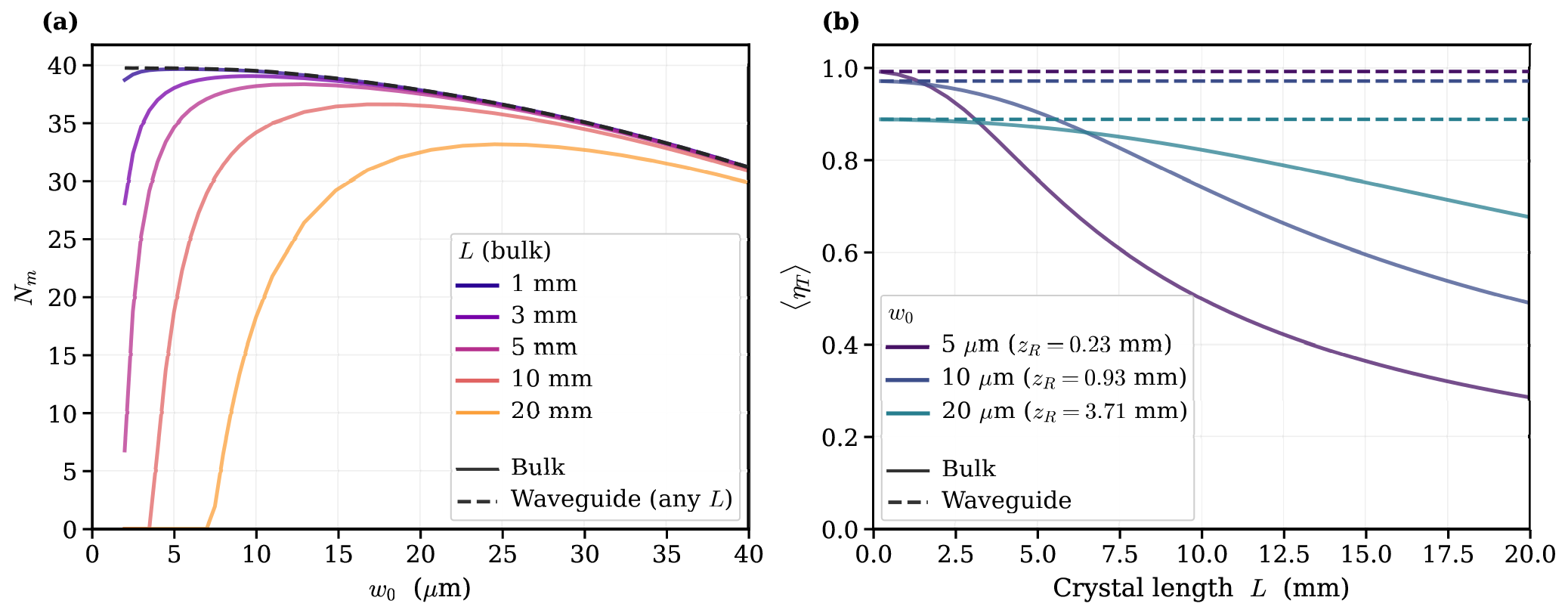}
    \caption{Effect of the crystal length $L$ in Pr$^{3+}$:YSO at $P=8.5$~mW, $\alpha_{\mathrm{loss}} = 0$. (a) $N_m$ with respect to $w_0$ in the waveguide and in the bulk geometry for several crystal lengths. (b) $\langle\eta_T\rangle$ with respect to $L$ at $\tau_c=0.5~\mu$s for the lossless waveguide and the bulk geometry at several mode radii $w_0$.}
    \label{fig:length_Nm}
\end{figure*}

Figure~\ref{fig:length_Nm}(a) shows $N_m$ with respect to $w_0$ in Pr$^{3+}$:YSO at $P=8.5$~mW, in the waveguide and in the bulk geometry, for crystal lengths between 1 and 20~mm. In the waveguide, $N_m$ follows a single curve, independent of $L$. In the bulk geometry, $N_m$ decreases as $L$ increases, and more strongly at small $w_0$ as a consequence of the beam divergence: at $w_0=5~\mu$m, $N_m$ decreases from 39 at $L=1$~mm to 18 at $L=10$~mm and 0 at $L=20$~mm, while the waveguide gives $N_m=39$ for all lengths.

Figure~\ref{fig:length_Nm}(b) shows $\langle\eta_T\rangle$ with respect to $L$ at $P=8.5$~mW and $\tau_c$ fixed to a value of $0.5~\mu$s, for $w_0=5$, 10 and $20~\mu$m. In the waveguide, $\langle\eta_T\rangle$ does not depend on $L$. In the bulk geometry, $\langle\eta_T\rangle$ decreases as $L$ increases. It decreases faster as $w_0$ is reduced, once again as a consequence of the beam divergence ($z_R=0.23$~mm at $w_0=5~\mu$m and 3.71~mm at $w_0=20~\mu$m). For $w_0=5~\mu$m, $\langle\eta_T\rangle$ decreases from 0.90 at $L=3$~mm to 0.29 at $L=20$~mm, against 0.99 in the waveguide. For $w_0=20~\mu$m, it decreases from 0.88 at $L=3$~mm to 0.68 at $L=20$~mm, against 0.89 in the waveguide.

\subsubsection{Effect of linear loss $\alpha_\mathrm{loss}$.} \label{sec:alpha_loss}

Linear propagation losses in the waveguide are introduced in Eq.~\eqref{eq:rabigeom} through $\alpha_\mathrm{loss}$. The control field then decreases along $z$, so that ions near the output face of the crystal are exposed to a weaker field than ions near the input face. We consider $\alpha_\mathrm{loss}=0$, 5, 10 and 20~dB\,cm$^{-1}$, applied to the waveguide only. Reported propagation losses in single-crystal oxide waveguides range from below 0.1~dB\,cm$^{-1}$ for optimised etching processes to a few dB\,cm$^{-1}$~\cite{corrielli_integrated_2016,zhou_photonic_2023,seri_laser-written_2018}, so that the values considered here range from the lossless case to an order of magnitude above typical values.

\begin{figure*}[t]
    \centering
    \includegraphics[width=\linewidth]{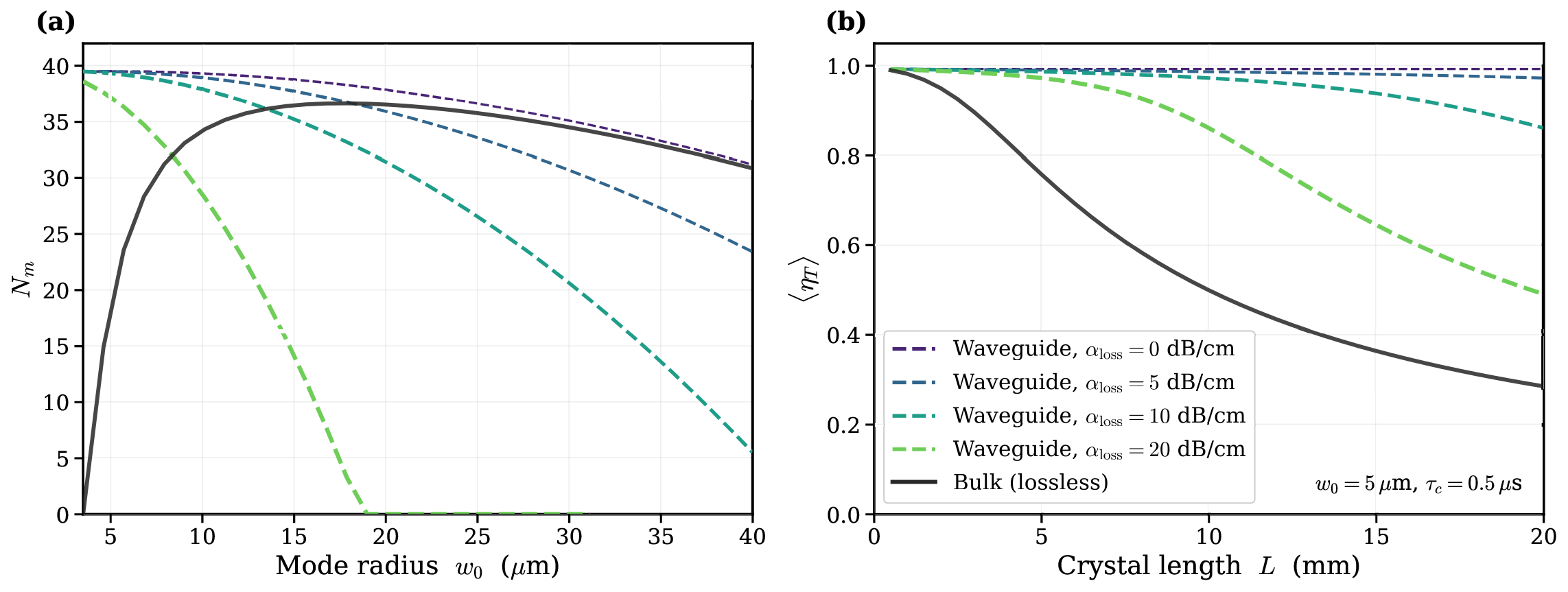}
    \caption{Effect of waveguide propagation losses $\alpha_\mathrm{loss}$ in Pr$^{3+}$:YSO at $P=8.5$~mW, compared with the lossless bulk geometry. (a) $N_m$ with respect to $w_0$ ($L=10$~mm). (b) $\langle\eta_T\rangle$ with respect to $L$ at $w_0=5~\mu$m and $\tau_c=0.5~\mu$s.}
    \label{fig:loss}
\end{figure*}

Figure~\ref{fig:loss}(a) shows $N_m$ with respect to $w_0$ for $L=10$~mm and $P=8.5$~mW. The full black curve corresponds to the bulk geometry, which has no losses, and is therefore the same as in Fig.~\ref{fig:tauc_nm_power}(b). In the waveguide, $N_m$ keeps its maximum value of 39 at small $w_0$: there, the Rabi frequency is high enough for $\tau_c^\eta$ to remain shorter than $\tau_{c,\mathrm{floor}}$ despite the attenuation, so that $\tau_c^\mathrm{min}=\tau_{c,\mathrm{floor}}$ and losses have no effect on $N_m$. As $w_0$ increases, $\Omega_0\propto1/w_0$ decreases, and $\tau_c^\eta$ eventually exceeds $\tau_{c,\mathrm{floor}}$; beyond this point, $\tau_c^\mathrm{min}$ increases and $N_m$ decreases. Since losses lower the Rabi frequency near the output face, the transision between the two $\tau_c$ regimes is reached at smaller $w_0$ as $\alpha_\mathrm{loss}$ increases. As a result, the waveguide configuration starts to store less modes than the bulk geometry for $w_0>18$, 14 and $8.5~\mu$m for $\alpha_\mathrm{loss}=5$, 10 and 20~dB\,cm$^{-1}$ respectively.

Figure~\ref{fig:loss}(b) shows $\langle\eta_T\rangle$ with respect to $L$ at $w_0=5~\mu$m, $P=8.5$~mW and $\tau_c=0.5~\mu$s. Unlike in Fig.~\ref{fig:length_Nm}(b), $\langle\eta_T\rangle$ is no longer constant with respect to $L$ in the waveguide, and decreases faster as $\alpha_\mathrm{loss}$ increases. At $L=10$~mm, it remains above 0.97 for losses up to 10~dB\,cm$^{-1}$, and drops to 0.86 for 20~dB\,cm$^{-1}$.

We emphasise that the effect of $\alpha_\mathrm{loss}$ is only considered here on $\eta_T$. In a SW-AFC QM, the echo propagates through the crystal before leaving it, so that propagation losses also reduce $\eta_\mathrm{AFC}$. This contribution is not included in the present analysis.

\subsubsection{Input and control waists.}\label{sssec: waist match} Up to this point, we have considered $w_0^i=w_0^c=w_0$, i.e.\ the input and control modes have the same waist and divergence. In a single-mode waveguide this is a prerequisite, since both beams share the same mode. In bulk geometries, the two beams can be different, and the control beam is usually set to be larger than the input beam, in order to keep the control Rabi frequency more homogeneous in the input beam volume~\cite{chen_efficient_2025}. This can however be difficult to achieve for long samples, as divergence is more pronounced, and a tighter focus on the input than on the control can result in a larger input beam than control beam at some point along the crystal. In this section, we explore different configurations of control and input waists in the bulk geometry, and compare them to the waveguide case.

\begin{figure}[h]
    \centering
    \includegraphics[width=\linewidth]{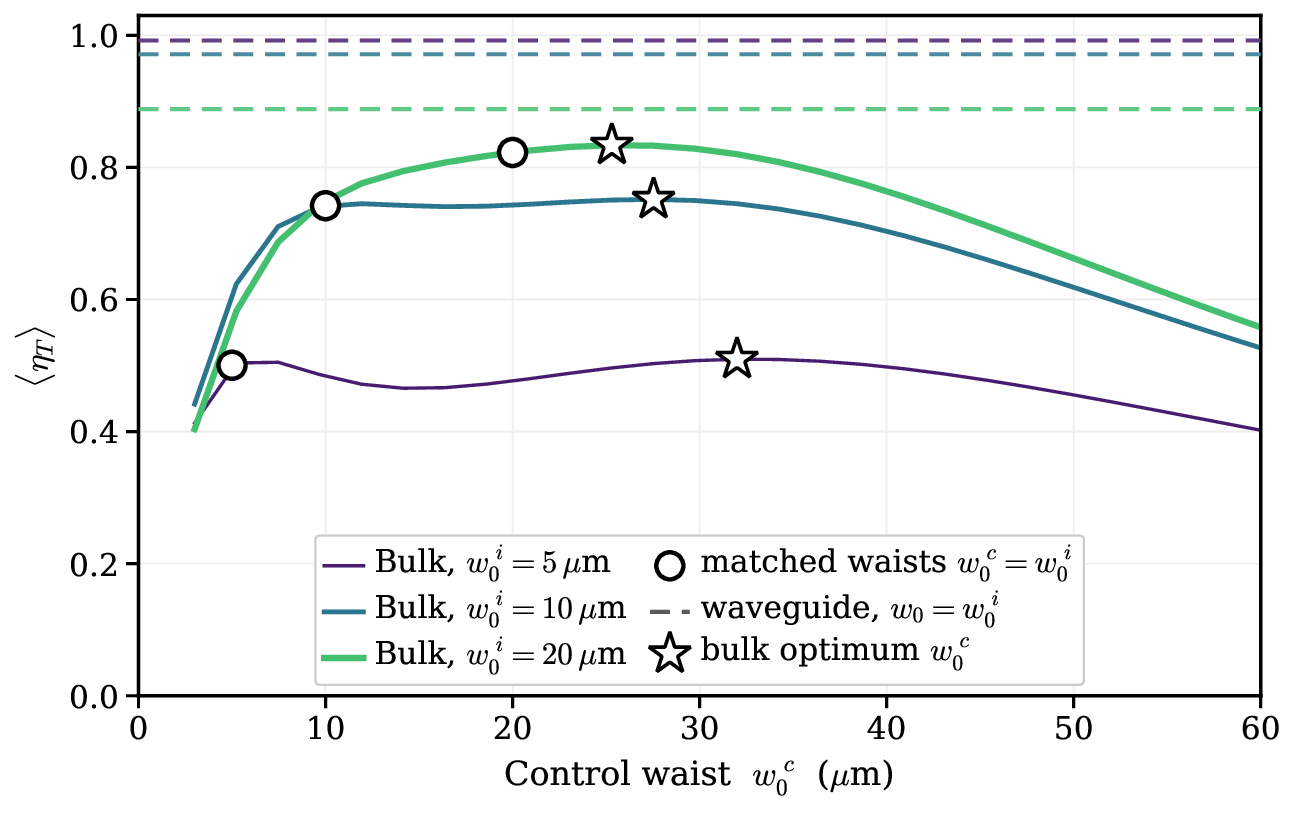}
    \caption{$\langle\eta_T\rangle$ with respect to the control waist $w_0^c$ in the bulk geometry, for
several input waists $w_0^i$, at $\tau_c=0.5~\mu$s, $P=8.5$~mW and $L=10$~mm. Circles: $w_0^c=w_0^i$.
Stars: optimal $w_0^c$.}
    \label{fig:decoup_waist}
\end{figure}

Figure~\ref{fig:decoup_waist} shows $\langle\eta_T\rangle$ with respect to $w_0^c$ in the bulk geometry, for $w_0^i=5$, 10 and $20~\mu$m, at $\tau_c=0.5~\mu$s, $P=8.5$~mW, $L=10$~mm and $\alpha_\mathrm{loss}=$~0. The circles correspond to $w_0^c=w_0^i$, and the stars to the value of $w_0^c$ giving the highest efficiency for a given $w_0^i$, which would change for a different $L$. This optimal control waist is $w_0^c\simeq32$, 28 and $25~\mu$m for $w_0^i=5$, 10 and $20~\mu$m respectively: we make the same observation as Ref.~\cite{chen_efficient_2025}, that the optimum is in general achieved for $w_0^c>w_0^i$. In the waveguide, where $w_0^c=w_0^i$, $\langle\eta_T\rangle=0.99$, 0.97 and 0.89 for $w_0^i=5$, 10 and $20~\mu$m, against 0.51, 0.75 and 0.83 in the bulk geometry with the optimal control waist: under these conditions, the waveguide always gives a higher efficiency.

\subsection{Discussion}

Based on parameters from Pr$^{3+}$:YSO QM experiments, we varied the optical power, the crystal length, the propagation losses and the input and control waists, and compared the bulk and waveguide geometries. The differences between the two configurations stem from the divergence of the free-space beam over the crystal, set by the ratio between $L$ and $z_R$: the waveguide advantage is largest at small mode radii and for long crystals, and becomes negligible when $z_R\gtrsim L$.

At the nominal power $P=8.5$~mW and $L=10$~mm, the bulk geometry performs best for $w_0\simeq17~\mu$m ($z_R\simeq3$~mm), where, considering our parameters, 36 temporal modes can be stored, against 39 in the waveguide. However, as soon as the optical power is reduced or the crystal length increased, the difference between the optimal bulk configuration and the waveguide becomes more significant. When the power decreases (Fig.~\ref{fig:tauc_nm_power}), the bulk geometry stores fewer modes, and no longer reaches the efficiency threshold below about 0.5~mW, whatever the waist. In contrast, the waveguide is still able to store more than 30 temporal modes at the lowest power considered. This is particularly relevant for QM scalablility (i.e using spatial multiplexing), in which the available optical power must be shared among several QMs. It is also convenient for systems with weak oscillator strengths, which would require high CP powers used in a bulk configuration (see Sec.~\ref{sec:othersys}). Low optical powers may also reduce the fluorescence noise induced by the CPs and the heat load on the cryostat, and therefore improve the QM performances.

When the crystal length increases (see Fig.~\ref{fig:length_Nm}), $N_m$ decreases in the bulk geometry, from 39 to 18 at $w_0=5~\mu$m between $L=1$ and 10~mm, whereas it does not depend on $L$ in a lossless waveguide. These multiplexing capability advantages are moderated by propagation losses, which introduce a longitudinal dependence in the waveguide geometry, and reduce the range of mode radii for which the waveguide outperforms the bulk geometry (see Fig.~\ref{fig:loss}). The waveguide geometry nevertheless remains relevant for the low-concentration samples that require long crystals to reach a high optical depth.

Finally, the waveguide geometry prevents the use of a control beam larger than the input beam, which in the bulk geometry improves the homogeneity of the Rabi frequency inside the input beam volume. In the bulk geometry, an optimal control waist can be found for each input waist; however, the resulting efficiency still never reaches the waveguide value (see Fig.~\ref{fig:decoup_waist}). In bulk QMs, a small angle is also generally set between the input and control beams in order to separate them spatially, which is not possible in a single-mode waveguide.

\section{Cases of E\lowercase{u}$^{3+}$:YSO and $^{171}$Y\lowercase{b}$^{3+}$:YSO}\label{sec:othersys}

We now apply the model to Eu$^{3+}$:YSO and $^{171}$Yb$^{3+}$:YSO, which differ from Pr$^{3+}$:YSO by their accessible memory bandwidth and by the oscillator strength of the relevant optical transition (Table~\ref{tab:AFC data}).

In Eu$^{3+}$:YSO, the memory operates on the $^7$F$_0(0)$--$^5$D$_0(0)$ transition at 580~nm. Its AFC bandwidth is narrower than in Pr$^{3+}$:YSO (1.5 against 4~MHz), which reduces the necessary chirp bandwidth, but the oscillator strength of the transition is lower ($f=1.3$--$3.1\times10^{-8}$~\cite{konz_temperature_2003,lauritzen_spectroscopic_2012}, compared to $f=3.0$--$9.7\times10^{-7}$ for the $^3$H$_4(0)$--$^1$D$_2(0)$ transition of Pr$^{3+}$~\cite{equall_homogeneous_1995,nilsson_hole-burning_2004}), so that the control powers used in Eu$^{3+}$:YSO experiments are much higher (385~mW against 8.5~mW for Pr$^{3+}$:YSO).

In $^{171}$Yb$^{3+}$:YSO, the memory operates on the $^2$F$_{7/2}(0)$--$^2$F$_{5/2}(0)$ transition at 980~nm. Its hyperfine splittings, of [500--1000]~MHz~\cite{welinski_high-resolution_2016}, are much larger than those of Pr$^{3+}$ (10.2 and 17.3~MHz in the ground state~\cite{equall_homogeneous_1995}), which allows a much larger AFC bandwidth, typically 100~MHz~\cite{sanchez_mejia_broadband_2025}. The chirp must then sweep over 120~MHz, which places $\tau_{c,\mathrm{floor}}$ at 5~ns. Following Eq.~\eqref{eq:adiab_tauc} (see App.~\ref{app:CHS plane}), reaching $\eta_\mathrm{th}$ at such short durations requires Rabi frequencies of several tens of MHz.

\begin{figure*}[t]
    \centering
    \includegraphics[width=\linewidth]{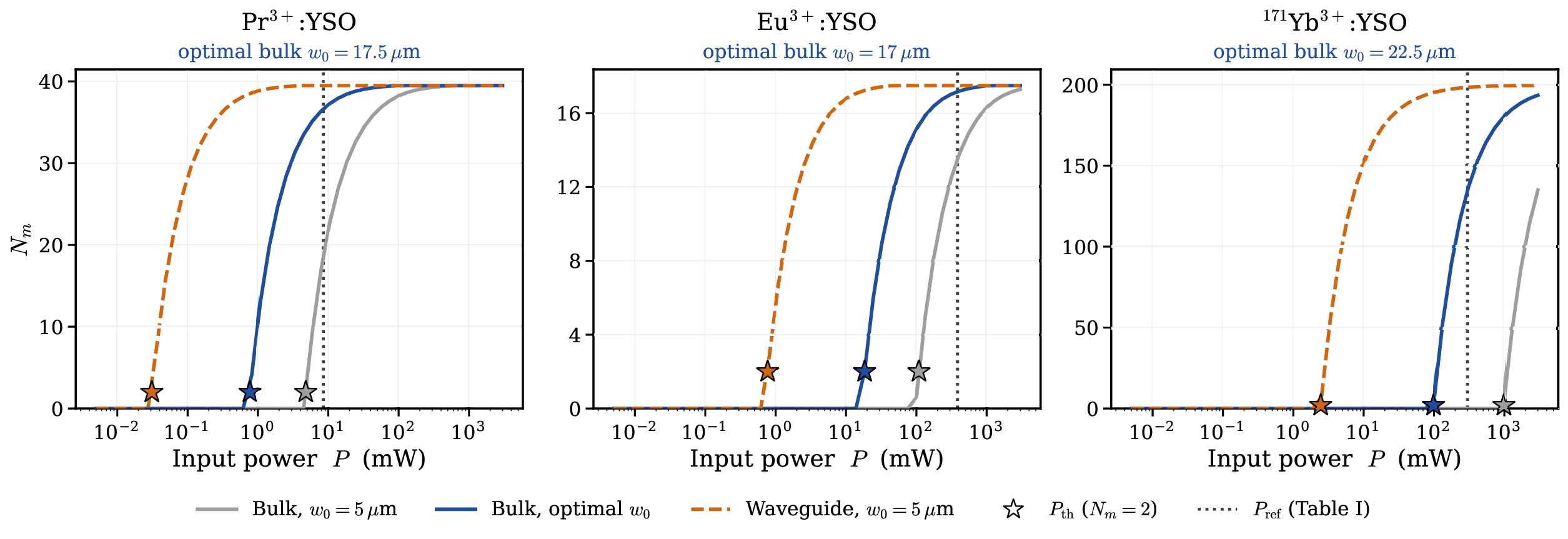}
    \caption{Temporal multiplexing capacity $N_m$ with respect to the input power $P$ for the three systems, in the waveguide at $w_0=5~\mu$m (dashed) and in the bulk geometry at $w_0=5~\mu$m and at its optimal waist (solid). Stars: threshold power $P_\mathrm{th}$ ($N_m=2$, Table~\ref{tab:pth}). Dotted line: reference power of Table~\ref{tab:AFC data}. $L=10$~mm, $\eta_\mathrm{th}=0.9$, $\alpha_\mathrm{loss}=0$.}
    \label{fig:gainvspower}
\end{figure*}

Figure~\ref{fig:gainvspower} shows the temporal multiplexing capacity $N_m$ with respect to the optical power $P$ for the three atomic systems, with $w_0^i=w_0^c$, $\alpha_\mathrm{loss}=0$ and $L=10$~mm, in the waveguide at $w_0=5~\mu$m and in the bulk geometry both at $w_0=5~\mu$m and at the waist giving the best control efficiency. In all cases, $N_m$ increases with $P$ up to a plateau, corresponding to $\tau_c^\mathrm{min}=\tau_{c,\mathrm{floor}}$ (Eq.~\eqref{eq:taumin}), where $N_m$ is capped by the memory bandwidth only. At $w_0=5~\mu$m, this plateau is reached for optical powers two orders of magnitude smaller in the waveguide than in the bulk geometry. When $P$ decreases, $N_m$ decreases in all cases, down to a point where multiplexing is no longer possible ($N_m<2$). Table~\ref{tab:pth} gives the corresponding threshold power $P_\mathrm{th}$ (stars in Fig.~\ref{fig:gainvspower}) for the same three configurations. As for Pr$^{3+}$:YSO (Sec.~\ref{sec:PrYSO case}), there is an optimal waist in the bulk geometry, of 17 to $22.5~\mu$m depending on the system, for which $P_\mathrm{th}$ is the lowest.

\begin{table*}[t]
\caption{\label{tab:pth}%
Threshold power $P_\mathrm{th}$ for temporal multiplexing ($N_m\geq2$) at
$L=10$~mm. The bulk geometry is given both at mode radius $w_0=5~\mu$m
(matched to the waveguide) and at the waist minimising $P_\mathrm{th}$
(optimal bulk waist). The last two columns give the ratio between bulk and
waveguide threshold powers.}
\begin{ruledtabular}
\begin{tabular}{lccccc}
 & \multicolumn{2}{c}{$P_\mathrm{th}^\mathrm{bulk}$ (\si{\milli\watt})}
 & $P_\mathrm{th}^\mathrm{wg}$ (\si{\milli\watt})
 & \multicolumn{2}{c}{\textrm{Ratio} $P_\mathrm{th}^\mathrm{bulk}/P_\mathrm{th}^\mathrm{wg}$} \\
\cline{2-3}\cline{4-4}\cline{5-6}
\textrm{System} & $w_0 = 5$~\si{\micro\meter} & optimum ($w_0$)
                & $w_0 = 5$~\si{\micro\meter}
                & $w_0 = 5$~\si{\micro\meter} & optimum \\
\colrule
Pr$^{3+}$:YSO         & 4.78 & 0.77 (17.5~\si{\micro\meter}) & 0.031 & 154 & 25 \\
Eu$^{3+}$:YSO         & 109  & 18.4 (17.0~\si{\micro\meter}) & 0.771 & 141 & 24 \\
$^{171}$Yb$^{3+}$:YSO & 986  & 98.6 (22.5~\si{\micro\meter}) & 2.45  & 402 & 40 \\
\end{tabular}
\end{ruledtabular}
\end{table*}

In Pr$^{3+}$:YSO and Eu$^{3+}$:YSO, the MHz-range AFC bandwidth sets $\tau_{c,\mathrm{floor}}$ to 0.133 and 0.354~$\mu$s respectively, which caps $N_m$ to 39 and 17. At their reference powers (see Table ~\ref{tab:AFC data}), the Rabi frequency is high enough for both geometries to reach this cap at the optimal bulk waist. In these conditions, the waveguide confinement reduces the power required to perform temporal multiplexing, from 0.77 to 0.031~mW for Pr$^{3+}$:YSO and from 18 to 0.77~mW for Eu$^{3+}$:YSO, i.e.\ by a factor of about 25 in both cases. Although their AFC bandwidths differ by a factor of 2.7 and their reference powers by a factor of 45, the two systems show similar ratios, because the bandwidth and the oscillator strength change $P_\mathrm{th}$ by the same factor in both geometries: the ratio is set by the propagation of the free-space beam, i.e.\ by $L$ and $z_R=\pi nw_0^2/\lambda$.

$^{171}$Yb$^{3+}$:YSO is different in that the 100~MHz bandwidth sets $\tau_{c,\mathrm{floor}}$ to 5~ns. In this case, $N_m$ is not limited by $\tau_{c,\mathrm{floor}}$, but by the attainable Rabi frequency. $^{171}$Yb$^{3+}$:YSO is therefore the only system studied here for which confinement also significantly increases the number of stored modes at the reference power: the waveguide stores 198 modes, close to the maximum of 199 set by $\tau_{c,\mathrm{floor}}$, against 134 in the bulk geometry at its optimal waist, i.e.\ an increase of about 50\%. The ratio of threshold powers is also larger (40 with respect to the optimal bulk waist). Another reason for this larger ratio is the longer wavelength of $^{171}$Yb$^{3+}$:YSO, for which $z_R$ is 38\% shorter than at 606~nm for the same $w_0$: repeating the calculation for $^{171}$Yb$^{3+}$:YSO with $\lambda=606$~nm would give ratios of 154 and 25 (matched $w_0 = 5$~\si{\micro\meter} and optimal waists), identical to those of Pr$^{3+}$:YSO.

\section{Discussions}\label{sec:discussions}

The main effect of light confinement using waveguides found in this work is a reduction of the control power required for temporal multiplexing. Operating at low power is beneficial for several reasons. Control pulses can generate fluorescence noise, which impacts the QM fidelity; reducing the control optical power can therefore help to mitigate this issue. A high optical power in the cryostat can also increase the cryogenic heat load, and repeated operation could raise the temperature of the sample and reduce the coherence time, which directly impacts the QM efficiency and storage time. Moreover, at some particular wavelengths, reaching optical powers above 100~mW can be difficult, because few gain optical media are available, and due to the power limitations of electro-optic modulators~\cite{welinski_wideband_2024}. Reducing the required power therefore lifts a hardware constraint. This is particularly the case for Eu$^{3+}$:YSO, whose weak oscillator strength calls for high powers, and for which the waveguide reduces the required power the most: the full multiplexing capacity is reached with 46~mW, and multiplexing starts from 0.77~mW, whereas bulk experiments use several hundreds of mW.

The waveguide geometry is also relevant for increasing the optical depth $d=\alpha L$. For a given comb finesse, the AFC echo efficiency $\eta_\mathrm{AFC}$ is maximal at an optimal optical depth~\cite{afzelius_multimode_2009}, which is often large. The absorption coefficient $\alpha$ is set by the dopant concentration, which cannot always be increased: in Kramers systems such as $^{171}$Yb$^{3+}$ and Er$^{3+}$, stronger spin-spin interactions enhance spectral diffusion and compromise the optical and spin coherence~\cite{car_etude_2019, bottger_optical_2006}, so that concentrations are typically kept at the 10~ppm level or below. Reaching high optical depths in the bulk geometry is then difficult: it requires either multiple passes through the sample~\cite{schraft_stopped_2016}, or long samples, with a strong limitation on the beam focusing, and therefore on the Rabi frequency, as shown in Sec.~\ref{sec:L scaling} and Ref.~\cite{businger_optical_2020}. The absence of beam divergence in waveguides makes it possible to work with longer samples while keeping a strong light confinement. Some waveguide technologies also allow bends, so that meander structures could provide long optical paths in compact samples. Waveguides however generally exhibit propagation losses, which reduce $\langle\eta_T\rangle$ along the crystal (Sec.~\ref{sec:alpha_loss}) and the storage efficiency. The optimal crystal length then results from a trade-off between optical depth and propagation losses, which is not addressed here and depends heavily on the fabrication method.

In addition, the optical pumping used to prepare the comb also benefits from the higher and more uniform intensity of the guided mode, which could reduce the residual absorption between the comb teeth; this effect is not quantified here. More generally, beyond reducing the CP power and/or duration requirement, integrated optics offers a significant advantage for the scalability of QM. Arrays of waveguides can be fabricated in the same crystal and addressed more easily within a single cryostat, thereby enabling spatial multiplexing alongside the temporal multiplexing \cite{pu_experimental_2017,ou_multichannel_nodate}. In addition, the low control power required per waveguide makes it possible to address several channels using a single source. Guided memories can be fibre-coupled, and potentially directly connected to existing fibre networks. Technological processes can provide useful passive components, such as couplers, multiplexers and demultiplexers, or resonators, which could be integrated on the same chip. Hybrid photonic circuits coupling the QM to other platforms can also be considered, such as thin-film lithium niobate on insulator for in-situ modulation or frequency conversion, or silicon for superconducting nanowire single-photon detectors, which also operate at cryogenic temperature.

Several fabrication routes are currently explored to realise REIDC waveguides~\cite{labonte_integrated_2024, zhou_photonic_2023}. Waveguides written by femtosecond lasers in the host crystal have led to integrated QMs~\cite{corrielli_integrated_2016,seri_laser-written_2018}, and recently to the highest storage efficiency reported in integrated REIDC ($\approx69\%$ at the single-photon level~\cite{meng_efficient_2026}), comparable to the best results in bulk platforms~\cite{hedges_efficient_2010}. The refractive index change induced by femtosecond writing is however small, which limits the confinement. Another promising route consists in fabricating crystalline waveguides directly from the host crystal~\cite{chan_crystalline_2025}: a sample is mechanically polished down to micrometric dimensions before being shaped using lithography and etching techniques. The higher index contrast of such structures gives access to the mode radii of a few micrometres for which the waveguide advantage is largest (Sec.~\ref{sec:prysomux}), and this top-down approach potentially has a limited impact on the coherence properties of the ions, as light interacts with deeply nested ions.

Some questions remain to be clarified about guided memories. In bulk memories, the input and control modes are separated by a small angle between the two beams, which spatially filters the control pulse out of the input optical path; this angle is small enough for the mode overlap to remain very good, and has almost no influence on $\eta_T$~\cite{chen_efficient_2025}. In a single-mode waveguide, the input and control fields share the same spatial mode, so that this spatial filtering is not available, which could potentially affect the QM performance; it is not known yet to what extent. Other filtering methods could be used, possibly integrated: temporal gating of the detection, polarisation filtering, or spectral filtering exploiting the frequency difference between the control and input fields, e.g.\ with a spectral hole burnt in a second doped crystal~\cite{seri_quantum_2017}. The lower control powers allowed by the waveguide are also expected to reduce control-induced fluorescence. Coupling the waveguide to optical fibres can introduce losses, in particular at cryogenic temperature, but several studies have shown that low coupling losses are achievable~\cite{corrielli_integrated_2016, zhao_low-loss_2023, krumrein_precise_2024}. Finally, depending on the method~\cite{labonte_integrated_2024, zhou_photonic_2023}, waveguide fabrication could introduce additional strain, broadening of the optical and spin transitions and reducing $\eta_\mathrm{AFC}$ and the coherence time~\cite{craiciu_nanophotonic_2019, marzban_observation_2015, zhong_nanophotonic_2015}; those impacts remain to be precisely evaluated for each fabrication technique.

\section{Conclusion}

This article reports on the relevance of waveguides for the efficient control of solid-state QMs. In particular, we evaluated the interest of an efficient and rapid control to increase the temporal multiplexing capacity of photon storage, which has a strong impact on the entanglement distribution rate in a quantum network.

To this end, we model transfer efficiency of CP in free-space and waveguide geometries, applied to the SW-AFC storage protocol. We compare the multiplexing capability for both configurations and different atomic species used for solid-state QMs. We show that waveguides allow the use of shorter CPs at small mode radii, where free-space beams undergo significant divergence over the crystal length. This advantage is most pronounced at low power and for long crystals, and remains robust in the presence of propagation losses of a few dB\,cm$^{-1}$. For the memory bandwidths used experimentally, the waveguide reaches the same temporal multiplexing capacity as the bulk geometry with a much lower optical power in Pr$^{3+}$:YSO and Eu$^{3+}$:YSO, which is of interest both for noise and for practical implementation. For the broadband $^{171}$Yb$^{3+}$:YSO memory, it also increases the number of stored temporal modes by about 50\% at the reference power. Since the analysis only relies on adiabatic population transfer, we believe that the same benefits will apply to other protocols, such as ROSE \cite{damon_revival_2011} or NLPE \cite{ma_elimination_2021}. Besides these gains on the control pulses, waveguides offer other advantages, such as spatial multiplexing, fibre compatibility and integration with other photonic functions. Together, these properties open the way toward efficient, highly multiplexed and scalable QMs.
\appendix
\section{Notations}\label{app:notations}
\renewcommand{\thetable}{\Alph{section}}

\begingroup
\newcommand{\mcol}[1]{\parbox[t]{0.60\columnwidth}{\raggedright #1\strut}}
\noindent\refstepcounter{table}\label{tab:notations}%
\parbox{\columnwidth}{\centering\small TABLE~\thetable.\ Main notations used throughout this work.}
\par\smallskip
\noindent\begin{tabular*}{\columnwidth}{@{\extracolsep{\fill}}ll@{}}
\hline\hline
\textrm{Symbol} & \textrm{Meaning}\\
\hline
$\Omega_c(t)$, $\Omega_c^\mathrm{max}$ & \mcol{Rabi frequency of the CP, peak value}\\
$\Omega_0$ & \mcol{Peak Rabi frequency at the waist (on axis), Eq.~\eqref{eq:rabiscale}}\\
$\Omega_\mathrm{ref}$, $w_{0,\mathrm{ref}}$ & \mcol{Reference Rabi frequency and waist (Table~\ref{tab:AFC data})}\\
$\tau_c=1/\beta$ & \mcol{Characteristic duration of the CHS pulse}\\
$\mu$ & \mcol{Chirp parameter, $\Gamma_\mathrm{chirp}=2\mu\beta$}\\
$A=\Omega_c^\mathrm{max}\tau_c$ & \mcol{Pulse area parameter}\\
$\Gamma_\mathrm{chirp}$ & \mcol{Chirp bandwidth}\\
$\Gamma_\mathrm{AFC}$, $1/\Delta$ & \mcol{Comb bandwidth, AFC rephasing time}\\
$\eta_T$, $\langle\eta_T\rangle$ & \mcol{Transfer efficiency, spatially and spectrally averaged value}\\
$\eta_\mathrm{th}$ & \mcol{Threshold efficiency (0.9)}\\
$\tau_c^\eta$ & \mcol{Shortest $\tau_c$ for which $\langle\eta_T\rangle=\eta_\mathrm{th}$}\\
\end{tabular*}
\par\nobreak\vspace{-\parskip}
\noindent\begin{tabular*}{\columnwidth}{@{\extracolsep{\fill}}ll@{}}
\phantom{$\Omega_\mathrm{ref}$, $w_{0,\mathrm{ref}}$} & \mcol{}\\[-2.2ex]
$\tau_{c,\mathrm{floor}}$ & \mcol{Lower bound on $\tau_c$ ($\mu=2$), Eq.~\eqref{eq:tau_floor}}\\
$\tau_c^\mathrm{min}$ & \mcol{$\max\{\tau_c^\eta,\tau_{c,\mathrm{floor}}\}$}\\
$\Delta t$ & \mcol{Duration over which the chirp sweeps the comb, Eq.~\eqref{eq:delta t}}\\
$N_m$ & \mcol{Number of stored temporal modes, Eq.~\eqref{eq:nmdef}}\\
$P_\mathrm{th}$ & \mcol{Threshold power for $N_m\geq2$}\\
$w_0$, $w_0^i$, $w_0^c$ & \mcol{Mode radius at waist; input and control waists}\\
$w(z)$, $z_R$ & \mcol{Beam radius, Rayleigh length}\\
$L$, $n$, $\lambda$ & \mcol{Crystal length, refractive index, wavelength}\\
$\alpha_\mathrm{loss}$ & \mcol{Waveguide propagation loss (dB\,cm$^{-1}$)}\\
$\rho(\Delta\omega)$ & \mcol{Spectral density of the ions to be inverted}\\
\hline\hline
\end{tabular*}
\par\medskip
\endgroup

    \section{Control pulse shape}\label{app:pulseshape}

In SW-AFC experiments, the most commonly used pulse shape is the HSH (hyperbolic-square-hyperbolic) pulse~\cite{tian_reconfiguration_2011}, which consists of two hyperbolic-secant edges joined by a central segment of constant amplitude and linear frequency chirp. The CHS pulse is the limit of the HSH pulse when the central segment shrinks to zero duration, so that the two edges merge into a single hyperbolic-secant envelope with a hyperbolic-tangent frequency sweep. HSH pulses have a better defined duration, and their central segment keeps the Rabi frequency at its maximum for a longer time, which makes the transfer more efficient than with CHS pulses.

However, only the CHS pulse admits a simple analytical form of the transfer efficiency (Eq.~\eqref{eq:transfer_simp}), which is exact regardless of the Rabi frequency, chirp bandwidth, pulse duration and detuning. The transfer efficiency of HSH pulses is only expressible in terms of hypergeometric and parabolic-cylinder functions~\cite{silver_selective_1985,landau_theory_1932,zener_non-adiabatic_1932,demkov_hypergeometric_1969}, and the analytical form used in practice~\cite{ortu_multimode_2022,businger_optical_2020} is an approximation requiring the Rabi frequency to be much lower than the chirp half-bandwidth. In the waveguide at $w_0=5~\mu$m, the ratio $\Gamma_\mathrm{chirp}/ \Omega_c^\mathrm{max}$ on axis is already 0.28 and 0.59 for Eu$^{3+}$:YSO and Pr$^{3+}$:YSO: as confinement gives access to high Rabi frequencies, this approximation is not applicable, whereas Eq.~\eqref{eq:transfer_simp} remains exact over the whole parameter range explored in this study. We therefore chose the CHS pulse for this study. For HSH pulses in general, a numerical integration of the Bloch equations is required, as in Ref.~\cite{chen_efficient_2025} for Eu$^{3+}$:YSO.

    \section{Behaviour of the CHS transfer efficiency in the $\mathrm{(A, \mu)}$ plane}\label{app:CHS plane}
    
Figure~\ref{fig:CHS pulse}(b) shows $\eta_T (\Delta\omega = 0)$ in the $(A, \mu)$ plane, thus providing a visual representation of the different behaviour regimes. 
Let us analyse in more detail the different regions of this plot: 
\begin{itemize}
    \item $A >\mu$ and $\mu < 2$: the cosine argument $\pi\sqrt{A^2-\mu^2}$ is real valued. The cosine function stays oscillatory at a rate given by $\pi\sqrt{A^2-\mu^2}$. The amplitude of this cosine function, given by $\mathrm{sech}^2(\pi\mu/2)$ is not negligible in this $\mu < 2$ regime (16\% at $\mu = 1$, 100\% at $\mu = 0$). The efficiency therefore depends on the exact value of A, much like conventional $\pi$-pulses. For example, in the $\mu = 0$ limit, $\eta_T = \sin^2(\pi A/2)$: full inversion occurs whenever $A = \Omega_c^{\mathrm{max}}\tau_c = 2n+1$, whereas for $A = 2n$ ($n \in \mathbb{N}$) the transfer efficiency vanishes independently of $\Delta\omega$. The pulse then behaves as a conventional $\pi$-pulse (or a $2n\pi$-pulse), at fixed $\tau_c$ and varying $\Omega_c^{\mathrm{max}}$.
    \item When $A >\mu$ and $\mu \geq 2$: Same oscillatory behaviour but the amplitude of the cosine function $\mathrm{sech}^2(\pi\mu/2)$ is below 0.74\%. 
    The transfer efficiency therefore shows oscillations but their amplitudes are small enough that in this regime, it becomes insensitive to the exact value of A and $\mu$, which underlies the resilience to Rabi-frequency inhomogeneity discussed in Sec.~\ref{sec:cpmodel}. Note that $\mu =\tau_c\Gamma_{\mathrm{chirp}}/2$ is not an independent parameter: once the chirp bandwidth is fixed (Sec.~\ref{sec:swafc}), $\mu$ is set by the pulse duration alone.
    \item $A<\mu$: The regime is monotonic in A and $\mu$, rising from $\eta_T = 0$ at A = 0 to $\tanh^2(\pi\mu/2)$ at $A = \mu$. In this regime, the loss takes the adiabatic form:
    \begin{align}
        1-\eta_T &\approx \exp\!\left[-\pi\left(\mu - \sqrt{\mu^2-A^2}\right)\right]\\
      &\approx \exp\!\left(-\pi\tau_c\frac{(\Omega_c^{\mathrm{max}})^2 }{\Gamma_{\text{chirp}}}\right)
         \label{eq:adiab_tauc}
    \end{align}
\end{itemize}

  \section{Extrapolation of the Rabi frequency calibration}\label{app:calibration}

The reference values of Table~\ref{tab:AFC data} are measured at $w_0=100~\mu$m, whereas this work mainly involves smaller beam waists, of a few $\mu$m. We want to verify here that the extrapolation of Eq.~\eqref{eq:rabiscale} over more than an order of magnitude in $w_0$ yields consistent results. Ref.~\cite{corrielli_integrated_2016} serves as a point of reference, since its optical nutation measurement determines the Rabi frequency directly in a guided mode. As the guided mode is elliptical, we define $w_\mathrm{eff}=\sqrt{w_xw_y}$, the waist of the circular Gaussian mode that has the same peak intensity for the same power, since $I_0=2P/(\pi w_xw_y)$. From the data of Ref.~\cite{corrielli_integrated_2016}, with $w_x=9.25~\mu$m and $w_y=7.9~\mu$m calculated from the $1/e^2$ beam diameters, we therefore consider $w_\mathrm{eff}=8.55~\mu$m.

Extrapolating the reference data of Table~\ref{tab:AFC data} to $P=2$~mW at $w_0=8.55~\mu$m yields $\Omega_0/2\pi=2.33$~MHz. The value measured in Ref.~\cite{corrielli_integrated_2016} is 1.60~MHz, the difference being attributed to the choice of the hyperfine transitions: in Refs.~\cite{ortu_multimode_2022,rakonjac_entanglement_2021}, the control pulses act on the $\pm3/2_g\rightarrow\pm3/2_e$ transition, whereas the nutation of Ref.~\cite{corrielli_integrated_2016} probes $\pm1/2_g\rightarrow\pm3/2_e$. With the relative oscillator strengths reported in Ref.~\cite{nilsson_hole-burning_2004}, 0.60 and 0.38 respectively, and $\Omega\propto d\propto\sqrt f$, transposing the measured value to the transition of Ref.~\cite{ortu_multimode_2022}%
 yields $\Omega_0/2\pi=2.01$~MHz. The residual difference (a ratio of 1.16 in Rabi frequency, i.e.\ 1.34 in power) can be attributed to the fact that the quoted value of 2~mW might be the incident optical power and not the coupled power. An injection efficiency of about 75\%, which is a reasonable value for laser-written waveguides~\cite{meng_efficient_2026}, could explain that difference. Also, it is difficult to accurately experimentally  determine Rabi frequencies~\cite{ortu_storage_2022}. The calculation can therefore be extrapolated to the optical parameters considered in this article.

Ref.~\cite{corrielli_integrated_2016} also measures the improvement of the Rabi frequency provided by the waveguide confinement, by comparison with a bulk beam under identical conditions, and reports an increase by a factor of 6.3. In this reference, the bulk beam is focused at the entrance face of a 10~mm crystal with a beam radius of $14.15~\mu$m. Adapting our model to the same configuration (beam waist at $z=-L/2$), and averaging the Rabi frequency uniformly over the volume enclosed by the beam envelope, the model gives a factor of 5.96, in agreement with the measurement and with the estimate of 5.7 given by the authors. With our convention (beam waist at $z=0$), the factor becomes 3.7. Unlike Eq.~\eqref{eq;spaceeta}, this average is not weighted by the intensity of the input mode.

   \section{Chirp margin and pulse duration floor}\label{app:tcfloor}
The chirp bandwidth $\Gamma_{\mathrm{chirp}}$ must strictly exceed the comb bandwidth $\Gamma_{\mathrm{AFC}}$. To ensure the ions that are spectrally at the edge of the AFC comb are also efficiently inverted, a margin between the chirp and comb bandwidth needs to be set. Setting a detuning $\Delta\omega = \Gamma_{\mathrm{AFC}}/2$ in Eq.~\eqref{eq:transfer_simp} and using $\mu =\tau_c\Gamma_{\mathrm{chirp}}/2$, the transfer efficiency at the comb edge relative to resonance reads: 
\begin{equation}
\frac{\eta_T(\Gamma_{\mathrm{AFC}}/2)}{\eta_T(0)} =
\frac{\cosh(\pi\mu) + 1}
{\cosh(\pi\mu) + \cosh\!\left(\pi\mu\,
\Gamma_{\mathrm{AFC}}/\Gamma_{\mathrm{chirp}}\right)} ,
\label{eq:app_edge}
\end{equation}
which depends on the margin $\Gamma_{\mathrm{chirp}}/\Gamma_{\mathrm{AFC}}$ and on $\mu$. To satisfy the condition $\mu\geq2$ discussed in Sec.~\ref{CHS pulse subsection} and Sec.~\ref{sec:ordering}, the CP duration has a minimal floor below which the transfer efficiency is sensitive to the value of $\text{A}$ and the Rabi frequency. All pulse durations considered need to be longer than this floor, noted $\tau_{\text{c, floor}}$ (See Eq.~\eqref{eq:tau_floor} in main text.)

This floor depends only on the chirp bandwidth. It is therefore a first limit on how short the CP can be made, alongside the adiabaticity requirement set by the attainable Rabi frequency.
Table~\ref{tab:edge} gives the transfer efficiency value (Eq.~\eqref{eq:app_edge}) for various $\mu$ and $\Gamma_{\mathrm{chirp}}/\Gamma_{\mathrm{AFC}}$ margin.
\begin{table}[htb]
\caption{\label{tab:edge}%
Transfer efficiency at the edge of the comb, relative to resonance, from
Eq.~\eqref{eq:app_edge}. Columns give the chirp margin
$\Gamma_{\mathrm{chirp}}/\Gamma_{\mathrm{AFC}}$.}
\begin{ruledtabular}
\begin{tabular}{cccc}
$\mu$ & $1.05$ & $1.2$ & $2$ \\
\colrule
2  & 0.58 & 0.74 & 0.96 \\
5  & 0.68 & 0.93 & 1.00 \\
8  & 0.77 & 0.99 & 1.00 \\
12 & 0.86 & 1.00 & 1.00 \\
\end{tabular}
\end{ruledtabular}
\end{table}

In this work, we chose $\Gamma_{\mathrm{chirp}} = 1.2\,\Gamma_{\mathrm{AFC}}$ throughout, which gives $\Delta t \simeq 2.4\,\tau_c$ (see Eq.~\eqref{eq:delta t}). At the shortest allowed duration $\tau_{\text{c, floor}}$ ($\mu = 2$), the transfer efficiency at the edge of the comb ($\Delta\omega = \Gamma_{AFC}/2$) is calculated to be a factor 0.74 smaller than at resonance $\Delta\omega = 0$, see Table~\ref{tab:edge}. This limits $\langle\eta_T\rangle_{spectral}$ to 0.93. One way to increase this limitation would be to increase the margin $\Gamma_{\mathrm{chirp}}/\Gamma_{\mathrm{AFC}}$. This would however have two limitations: First, this would require higher Rabi frequencies and therefore higher optical power. Second, the chirp must not overcome the frequency region surrounding the AFC which has been emptied from atomic population (usually called as spectral pit). The frequency range of this pit is generally limited by the hyperfine level energy structure. If the chirp overcomes this region, additionnal fluoresence noise would be generated. The margin value of $20\%$ retained here is therefore a compromise. The same margin is applied to the spectral averaging in Eq.~\eqref{eq:spectralavg}. 


\begin{acknowledgments}
We thank Pierre Cussenot, Jean Etesse and Anne Louchet-Chauvet for fruitful discussions. We also thank Flora Segur for the help reviewing the manuscript. The authors acknowledge the support and funding provided by the French Direction G\'en\'erale de l'Armement (DGA) and the French Agence Innovation D\'efense (AID).
\end{acknowledgments}

\section*{Data availability}
The data that support the findings of this study are available upon reasonable request from the authors.

\bibliographystyle{apsrev4-2}
\bibliography{references}

\end{document}